\documentclass[11pt]{article}
\usepackage{authblk}
\usepackage{amsmath, amssymb, amsfonts}
\usepackage{graphicx}
\usepackage[english]{babel}
\usepackage[round]{natbib}
\bibpunct[, ]{(}{)}{;}{a}{}{,}
\usepackage[colorlinks=true,linkcolor=blue,citecolor=blue,urlcolor=blue]{hyperref}
\usepackage{orcidlink}  
\usepackage{geometry}
\usepackage{setspace}
\usepackage{booktabs}
\usepackage{threeparttable}
\usepackage{subcaption}
\usepackage{enumitem}

\usepackage{fancyhdr}
\providecommand{\keywords}[1]{\par\noindent\textbf{Keywords: }#1}

\usepackage{amsthm}
\theoremstyle{definition}

\newcommand{\ThetaVec}{\boldsymbol{\theta}}

\usepackage{algorithm, algpseudocode}
\usepackage{titlesec, url, indentfirst, textcomp, appendix, listings, relsize, tocloft, float}
\usepackage[table,xcdraw]{xcolor}
\usepackage[most]{tcolorbox}
\usepackage{multirow}
\usepackage{array}
\usepackage{booktabs}
\usepackage{tablefootnote}
\usepackage{threeparttable}
\usepackage{makecell}

\usepackage{bm}

\definecolor{darkmagenta}{RGB}{139,0,139}

\date{}
\newcommand{\utwi}[1]{\mbox{\boldmath $ #1$}}

\title{
Detecting Multiple Structural Shifts in Gaussian Mixture Time Series with Copula-Based Markov Models}

\author[1]{Li-Hsien Sun\,\orcidlink{0000-0002-4085-5471}
\thanks{Corresponding author. Email:
\href{mailto:lihsiensun@ncu.edu.tw}{lihsiensun@ncu.edu.tw}}}

\author[2]{Cathy W.S. Chen\,\orcidlink{0000-0001-8727-8168}%
}

\author[1]{Travis C. Y. Hu}

\affil[1]{Graduate Institute of Statistics, National Central University, Chung-Li, Taiwan}

\affil[2]{Department of Statistics, Feng Chia University, Taichung, Taiwan}
\date{}

\begin{document}

\maketitle

\clearpage
\begin{abstract}
{{
Financial time series often undergo abrupt changes in serial dependence as market conditions evolve, but many changepoint methods focus mainly on shifts in means or variances. To address the data with feature on accommodate multimodality, skewness, heavy tails, and asymmetric serial dependence, we propose the copula-based Markov model combining combines rotated BB1 copula Markov models with two component Gaussian Mixture Models (GMM). Furthermore, a maximum likelihood based Pruned Exact Linear Time (PELT) algorithm through maximum likelihood estimation (MLE) is developed for detecting multiple changes in dependence regimes without requiring the number or locations of changepoints to be specified in advance.  Monte Carlo simulations evaluate detection accuracy across different sample sizes, dependence patterns, and regime configurations. Applications to the S\&P 500 and Bitcoin returns identify distinct dependence regimes linked to major financial events. Compared with cumulative sum procedures, the proposed framework detects additional changes in serial dependence and helps determine the number of regimes before estimating threshold or switching models.

}}
\end{abstract}

\bigskip

 
\newpage

\section{Introduction}
{{
Structural changes in financial time series may affect conditional means, variances, and serial dependence. Threshold, Markov switching, and smooth transition GARCH models accommodate regime changes in conditional means and volatility \citep{Chen2011}, but they may not adequately capture nonlinear dependence and asymmetric tail behavior. Copula-based models provide greater flexibility by separating marginal distributions from dependence structures and allowing upper and lower tail dependence to evolve over time.  {In particular, for sequential data analysis with nonlinear dependence, the copula-based $k$-th order Markov model is applied in various fields. See \citet{SHAKE2020} for instance.}

To model such evolving and asymmetric dependence structures, selecting a flexible copula family becomes particularly important. Among Archimedean copulas, the BB1 copula, classified by \citet{joe1997} as a flexible extension of the Clayton and Gumbel families, is attractive because it accommodates both upper and lower tail dependence. This feature is relevant for financial time series, where extreme positive and negative returns may have different degrees of temporal persistence across market regimes. {In a copula-based $k$-th order Markov framework}, the copula characterizes the serial dependence between consecutive observations. Rotated copula families provide a useful approach for extending asymmetric Archimedean copulas to settings with negative dependence \citep{nelsen2006}. Therefore, incorporating rotated BB1 copulas allows the transition dependence to capture negative serial association while retaining a tractable copula-based transition structure.

One widely used approach to structural break detection is the cumulative sum (CUSUM) procedure introduced by \citet{page1954}. Subsequent extensions address changepoints in time series, including retrospective variance changes \citep{Inclan1994} and structural breaks under serial dependence \citep{aue2013}. More recently, \citet{Starkotto2022} extend CUSUM-type procedures to copula-based dependence measures for testing and dating changes in dependence structures.

A complementary strand of research develops copula-based methods for modeling and detecting changes in dependence structures. For serially dependent time series, \citet{lin2019normalmixture} study likelihood-based estimation for a copula Markov model with normal mixture marginals, while \citet{sun2025COST} and \citet{emura2023changepoint} consider changepoint estimation for Gaussian and binomial time series. However, existing approaches mainly focus on parameter estimation under a single stationary model or on changepoint detection under specific marginal distributions. They do not jointly address multiple changes in asymmetric serial dependence when the marginal distribution displays multimodality, skewness, and heavy tails.

\citet{LuZhou2025} propose an adaptive kernel-based test for abrupt and smooth changes in contemporaneous copula dependence while allowing the marginal distributions to evolve over time. In contrast, the present study focuses on serial dependence within a single time series, represented by the dependence between consecutive observations $(Y_{t-1},Y_t)$. This distinction is important because financial returns may exhibit weak linear autocorrelation but substantial nonlinear and asymmetric tail dependence over time. To detect multiple changes in this form of dependence, the proposed likelihood-based segmentation framework combines rotated BB1 copulas, two-component Gaussian mixture marginals, and the pruned exact linear time (PELT) algorithm. The regime-specific transition likelihood jointly estimates the number and locations of changepoints and distinguishes changes in lower-tail and upper-tail serial dependence.
}}

The PELT algorithm proposed by \citet{killick2012} addresses the computational burden of multiple changepoint detection through an efficient pruning strategy. Approximate search methods may reduce computational cost, but they do not generally guarantee a globally optimal solution to the specified segmentation objective. Dynamic programming methods obtain the global minimizer of this objective, although classical implementations can be computationally demanding for long time series. Under suitable conditions, {the maximum likelihood based PELT algorithm} retains this optimization guarantee while substantially reducing computational cost. Here, exactness refers to exact minimization of the penalized segmentation objective rather than exact recovery of the true changepoints. Motivated by these advantages, this study incorporates the copula-based Markov transition density into the PELT cost function to detect multiple structural breaks in serial dependence, with particular emphasis on changes in asymmetric tail dependence across regimes. {In order to address the maximum likelihood based PELT method, we introduce the corresponding likelihood function and obtain the maximum likelihood estimation (MLE) for the proposed model. }

In practical applications, serial dependence structures may change over time, particularly during periods of financial stress or market instability. Such changes may affect the strength and asymmetry of tail dependence, making structural break detection challenging for financial time series. This study therefore considers a copula-based Markov changepoint model, where changepoints represent shifts in the underlying dependence regime. Since financial time series may contain multiple unknown changepoints, efficient estimation of their number
and locations is essential. Related multiple structural change models for GARCH processes in financial applications are discussed in \citet{Chen2021}.

Financial returns frequently display skewness, multimodality, heavy tails, and latent distributional heterogeneity that are difficult to adequately represent using a single Gaussian distribution. In practice, financial markets often alternate between distinct states, such as low-volatility and high-volatility periods or bull and bear market conditions, which motivates the use of finite mixture models \citep{mclachlan2000}. The two-component Gaussian mixture model (GMM) therefore provides a flexible and computationally tractable framework for modeling heterogeneous marginal behavior. Although regime-switching and hidden Markov models also employ mixture-type structures to characterize different market conditions \citep{Chen2009}, the objective of the current framework differs substantially. Rather than modeling latent state transitions through a probabilistic switching mechanism, the proposed approach adopts a two-component GMM as a flexible marginal specification within each segment. The primary objective is to detect structural changes in serial dependence through a copula-based changepoint framework.

The main contributions of this study are summarized as follows. First, {we propose the copula-based Markov model for distinguishing changes in the marginal distribution from changes in serial dependence. By combining rotated BB1 copulas with two-component Gaussian mixture marginals, it accommodates multimodality, skewness, and heavy tails while separately characterizing regime-specific dependence. The corresponding likelihood function and maximum likelihood estimation (MLE) are obtained. Note that the first order Markov model can be easily extended to the higher order one. 
 }

Second, we develop a likelihood-based segmentation criterion for detecting multiple structural changes in serial dependence. The segment cost is constructed from the regime-specific copula Markov transition likelihood, allowing PELT to obtain the global minimizer of the specified penalized segmentation objective. The contribution therefore lies in the construction of a dependence-sensitive segmentation criterion rather than in the PELT algorithm itself.

Third, the framework identifies separate changes in lower-tail and upper-tail dependence, including transitions between lower-tail-dominated and upper-tail-dominated regimes. It therefore provides a more informative characterization of financial regimes than methods based on a single dependence measure.
A useful practical implication is that the detected changepoints provide an empirical basis for determining the number and timing of regimes before estimating threshold, Markov-switching, or other regime-switching models.

The remainder of this paper is organized as follows. 
Section 2 introduces the mathematical framework of the two-component GMM and the BB1 copula. Section 3 presents the Optimal Partitioning and PELT algorithms for changepoint detection. Section 4 reports simulation studies to evaluate the performance of the proposed method under different dependence structures. Section 5 illustrates the proposed framework through applications to real financial datasets. Finally, Section 6 concludes the paper and discusses potential directions for future research.

\section{Main Results}
{In this section, we first introduce the BB1 copula-based Markov model for sequential Gaussian mixture data. The corresponding likelihood function and the MLE are obtained. Furthermore, to address the multiple structural shrifts, we incorporate the maximum likelihood PELT algorithm. }
\subsection{Copula-Based Markov Models}
 {Let $Y_t$ denote a sequential data observed at time $t=1,\ldots,n$. Given the parameter $\ThetaVec$, the conditional transition density for $Y_t$ and $Y_{t-1}$ is given by
\begin{equation}
f(y_t \mid y_{t-1}, \ThetaVec)
=
c\!\left(
G(y_{t-1}),G(y_t)\mid \ThetaVec
\right)
\cdot
g(y_t \mid \ThetaVec),
\end{equation}
where $G(\cdot)$ is the marginal distribution and $g(\cdot)$ is the marginal density function. The $c(\cdot,\cdot)$ is a br-variate copula function. 
 }
We then describe the two-component GMM used to capture heterogeneous marginal behavior in financial returns and introduce the BB1 copula for modeling asymmetric dependence structures with tail dependence. Finally, the resulting likelihood framework is incorporated into the Optimal Partitioning and PELT algorithms for multiple changepoint detection.

\subsubsection{Two-Component Gaussian Mixture Model}
To accommodate skewness, heavy tails, and heterogeneous distributional behavior commonly observed in financial returns, we model the marginal distribution of $Y_t$ using a two-component GMM given by
\[
g(y_t \mid \utwi{\psi})
=
\pi \phi(y_t;\mu_1,\sigma_1^2)
+
(1-\pi)\phi(y_t;\mu_2,\sigma_2^2),
\]
where $0<\pi<1$
denotes the mixing proportion,
$ \phi(y;\mu,\sigma^2)$ is the Gaussian density function with mean $\mu$ and variance $\sigma^2$, and $\utwi{\psi}=(\pi,\mu_1,\mu_2,\sigma_1^2,\sigma_2^2)$
collects all model parameters.  

The use of a GMM for marginal modeling is motivated by its flexibility in approximating complex probability distributions. Although the general framework may involve multiple mixture components, this study focuses on the two-component specification for simplicity and computational efficiency. The two-component GMM can accommodate heterogeneous distributional behavior, including skewness, multimodality, and heavy-tailed features that are difficult to capture using a single Gaussian distribution. In addition, the model remains computationally tractable and can be efficiently estimated using the Expectation--Maximization (EM) algorithm.

The two-component GMM specifies the marginal distribution of the financial return series. To characterize the serial dependence structure between consecutive observations, we subsequently employ a copula-based framework. In particular, we adopt the BB1 copula because of its flexibility in modeling asymmetric upper and lower tail dependence commonly observed in financial time series.

\subsubsection{BB1 Copula}
Copula functions provide a flexible framework for characterizing dependence structures independently of marginal distributions. The proposed copula-based modeling approach is motivated by Sklar's theorem \citep{sklar1959}, which states that any multivariate distribution can be decomposed into its marginal distributions and an associated copula function describing the dependence structure. This decomposition is particularly attractive in financial applications because it allows the marginal behavior and dependence structure to be modeled separately.

%
%
%

Within this study, we adopt the BB1 copula as the primary dependence model. The BB1 copula, also known as the Clayton--Gumbel copula, belongs to the Archimedean copula family and is characterized by the generator function
\[
\phi(t) = (t^{-\theta} - 1)^\delta.
\]
Its bivariate cumulative distribution function is given by
\[
C(u, v; \theta, \delta) = \left\{ 1 + \left[ (u^{-\theta} - 1)^\delta + (v^{-\theta} - 1)^\delta \right]^{1/\delta} \right\}^{-1/\theta}.
\]

The corresponding probability density function (PDF) is derived from the second-order mixed partial derivative of the cumulative distribution function given by 
\begin{align}
\nonumber c(u, v; \theta, \delta) = & \frac{\partial^2}{\partial u \partial v} C(u, v; \theta, \delta).\\
\nonumber =& \, C(u, v; \theta, \delta)^{1+2\theta} (u \cdot v)^{-\theta-1} (u^{-\theta}-1)^{\delta-1} (v^{-\theta}-1)^{\delta-1} \\
\nonumber& \times \left[ (u^{-\theta}-1)^\delta + (v^{-\theta}-1)^\delta \right]^{2/\delta-2} \\
 & \times \left\{ (\delta-1) \left[ (u^{-\theta}-1)^\delta + (v^{-\theta}-1)^\delta \right]^{-1/\delta} + \theta\delta + 1 \right\}\label{BB1}
\end{align}
The parameters satisfy the constraints $\theta>0$ and $\delta>1$. This parameterization enables the BB1 copula to capture asymmetric upper and lower tail dependence in a flexible manner. We next introduce the corresponding tail dependence measures.

\subsubsection*{Tail Dependence and Association Measures}

Tail dependence coefficients quantify the probability of joint extreme events occurring in the upper or lower tails of the distribution. For the BB1 copula, the lower and upper tail dependence coefficients are given by
\[
\lambda_U = 2 - 2^{1/\delta}, \quad \lambda_L = 2^{-1/(\theta\delta)}.
\]

The BB1 copula includes the Gumbel and Clayton copulas as special cases. Specifically, setting $\theta=0$ yields the Gumbel copula, which has upper-tail dependence only ($\lambda_U>0$, $\lambda_L=0$), whereas setting $\delta=1$ reduces the BB1 copula to the Clayton copula, which has lower-tail dependence only ($\lambda_U=0$, $\lambda_L>0$).
Furthermore, the overall strength of association can be summarized using the Kendall's rank correlation coefficient ($\tau$). For the BB1 copula, the resulting closed-form expression is:
\begin{equation}\label{eq:tau}
\tau = 1 - \frac{2}{\delta(\theta + 2)}.  
\end{equation}

{{\subsubsection*{Rotational Families and Negative Dependence}

The standard BB1 copula is a two-parameter model that unites the Clayton and Gumbel generators, allowing it to natively capture both upper-tail and lower-tail dependence (the top-right and bottom-left corners of the unit square, $[0,1]^2$). However, its internal density contour is radially asymmetric. Although the model captures extreme dependence in both tails, its rigid geometric structure imposes a predetermined direction of asymmetry. Consequently, it may not adequately represent datasets in which the tail asymmetry is reversed, such as cases where lower-tail crash dependence exhibits a sharper and more concentrated contour than upper-tail bull dependence. Furthermore, the standard generator is mathematically incapable of measuring negative serial association (divergence), which occurs exclusively in the off-diagonals (top-left and bottom-right) of the unit square.

To accommodate varying structural asymmetries and negative dependence without violating the strict positive parameter constraints of the Archimedean generator ($\theta > 0$, $\delta \ge 1$), we apply geometric rotations. These rotations apply transformations---such as $(1-u)$ and $(1-v)$---to the uniform marginal variables, physically mapping data into optimal configurations for the generator function. Let $C(u,v)$ denote the standard BB1 copula. 

The rotated versions provide complete flexibility for modeling all forms of serial dependence. The survival BB1 copula, corresponding to the $180^\circ$ rotation, is defined as:
\[
C_{180}(u,v) = u + v - 1 + C(1-u, 1-v).
\]
While the standard BB1 natively measures lower-tail dependence, the $180^\circ$ rotation physically inverts the unit square. This reverses the direction of the copula's structural asymmetry, providing a mirrored geometric fit when lower-tail dynamics dominate the dependence structure.

The $90^\circ$ and $270^\circ$ rotations allow the BB1 family to capture negative dependence by mapping the off-diagonals of the unit square back to the main diagonal. Specifically, the $90^\circ$ rotation is given by:
\[
C_{90}(u,v) = v - C(1-u, v),
\]
whereas the $270^\circ$ rotation is defined as:
\[
C_{270}(u,v) = u - C(u, 1-v).
\]
The latter provides a negative dependence structure with tail asymmetry reversed relative to the $90^\circ$ rotation.

To determine the optimal rotation for any given data segment within the changepoint detection algorithm, a two-step selection process is utilized. First, the empirical Kendall's $\tau$ is calculated for the segment to identify the direction of dependence. If $\tau > 0$, the candidate set is restricted to the families modeling positive dependence ($0^\circ$ and $180^\circ$). If $\tau \le 0$, the candidate set is restricted to the families modeling negative dependence ($90^\circ$ and $270^\circ$). Finally, both valid candidate rotations are fitted via maximum likelihood estimation (MLE). Because the rotations share identical parameter counts, the family that yields the maximized log-likelihood is definitively selected as the optimal dependence structure for that specific segment.


\subsubsection{Likelihood Functions and Maximum Likelihood Estimation}

To model serial dependence between consecutive observations, we construct the joint transition density of $(Y_{t-1},Y_t)$ by combining the marginal distributions with the BB1 copula density. Let $\ThetaVec = (\theta,\delta,\utwi{\psi})$ 
denote the collection of copula and marginal distribution parameters, where $\theta$ and $\delta$ are the BB1 copula parameters and $\utwi{\psi}$ represents the parameters of the two-component GMM. The conditional transition density is then given by
\begin{equation}
f(y_t \mid y_{t-1}, \ThetaVec)
=
c\!\left(
G(y_{t-1}),G(y_t)\mid \theta,\delta
\right)
\cdot
g(y_t \mid \utwi{\psi}).
\end{equation}

The log-likelihood of the joint transition density derived from the BB1 copula serves as the primary basis for the cost function $\mathcal{C}(\cdot)$ utilized in the following changepoint detection algorithms. The corresponding likelihood function for a sequence of observations $\mathbf{y} = (y_1, \dots, y_n)$ is:
\begin{equation}
    L(\ThetaVec \mid \mathbf{y}) = g(y_1 \mid \utwi{\psi}) \prod_{t=2}^{n} c\Big(G(y_{t-1} \mid \psi), G(y_t \mid \utwi{\psi}) \mid \theta, \delta\Big) g(y_t \mid \utwi{\psi}).
\end{equation}
Consequently, the log-likelihood function $\ell(\ThetaVec \mid \mathbf{y})$, which serves as the segment cost function for the PELT algorithm, is given by:
\begin{equation}\label{log-like}
    \ell(\ThetaVec \mid \mathbf{y}) = \sum_{t=1}^{n} \log g(y_t \mid \utwi{\psi}) + \sum_{t=2}^{n} \log c\Big(G(y_{t-1} \mid \utwi{\psi}), G(y_t \mid \utwi{\psi}) \mid \theta, \delta\Big).
\end{equation}
where the copula function $c$ is the BB1 copula function given by \eqref{BB1}. The marginal probability density function $g(y_t \mid \utwi{\psi})$ and cumulative distribution function $G(y_t \mid \utwi{\psi})$ for the 2-component GMM are explicitly defined as:
\begin{align}
g(y_t \mid \utwi{\psi})
&=
\frac{\pi}{\sigma_1}
\phi\left(\frac{y_t-\mu_1}{\sigma_1}\right)
+
\frac{1-\pi}{\sigma_2}
\phi\left(\frac{y_t-\mu_2}{\sigma_2}\right), \\
G(y_t \mid \utwi{\psi})
&=
\pi
\Phi\left(\frac{y_t-\mu_1}{\sigma_1}\right)
+
(1-\pi)
\Phi\left(\frac{y_t-\mu_2}{\sigma_2}\right),
\end{align}
with $\phi(\cdot)$ and $\Phi(\cdot)$ denoting the PDF and cumulative distribution function (CDF) of the standard normal distribution, respectively. The resulting marginal distribution is subsequently incorporated into the BB1 copula framework to construct the joint transition density. {Given the parameter space $\Theta=\{\bm{\theta}: \min_{i,j=1,2}\sigma_i/\sigma_j\leq \zeta>0\}$ introduced by \cite{Hathaway1985}, the corresponding maximum likelihood estimator through \eqref{log-like} defined as 
\begin{align*}
\hat{\bm{\theta}}=(\hat\theta , \hat\delta,\hat\psi)=\arg\max_{\bm{\theta}\in \Theta}{\ell(\bm{\theta})},
\end{align*}
and the second derivatives for the Hessian matrix are obtained in Appendix \ref{sec:supp-derivatives}}.

\subsection{Multiple Structural Shifts}

This section introduces the multiple changepoint detection framework based on the BB1 copula with Gaussian mixture marginals. (BB1-GMM). We first review the optimal partitioning framework underlying the PELT algorithm, which efficiently obtains the global minimizer of the specified penalized segmentation objective under suitable conditions. We then construct the segment-wise cost function from the BB1-GMM Markov likelihood and describe the associated estimation procedure.

\subsubsection*{Optimal Partitioning for Changepoint Detection}

\citet{yao1988} establish the optimal partitioning method, and \citet{jackson2005} later refine it. The method uses dynamic programming to obtain the global minimizer of a specified segmentation objective. This objective typically sums the segment costs and adds a penalty term $\beta$ for each changepoint:
\[
\sum_{i=1}^{m+1} \left \{\mathcal{C}(y_{(\tau_{i-1} + 1):\tau_i})+\beta \right\},
\]
with $y_{(a):b}=(y_a,\cdots,y_b)$ where $\mathcal{C}$ is the cost function for a given segment, and $\beta$ is a penalty to prevent over-fitting. The algorithm proceeds via dynamic programming, computing the minimum cost to segment the data up to each point in time sequentially. Let $F(t)$ denote this minimum cost for the data $y_{(1):t}$. The algorithm considers every possible location for the \textit{last} changepoint, $\tau$, where $0 \le \tau < t$, determined by the following recurrence relation:
\[
F(t) = \min_{0 \le \tau < t} \{ F(\tau) + \mathcal{C}(y_{(\tau+1):t}) + \beta \}
\]
with the initialization $F(0)=-\beta$. In this recurrence, $F(\tau)$ is the known optimal cost for the segment $y_{(1):\tau}$.The optimal partitioning recursion is summarized in Algorithm~\ref{alg:op}.

\begin{algorithm}[H]
\caption{Optimal Partitioning}
\label{alg:op}
\begin{algorithmic}[1]
    \State \textbf{Input:} A set of data $(y_1, y_2, \dots, y_n)$, a measure of fit $\mathcal{C}(\cdot)$, and penalty $\beta$.
    \State \textbf{Initialise:} Let $n = \text{length of data}$, $F[0] \gets -\beta$, $CP[0] \gets \text{NULL}$.
    \State \textbf{Iterate for $t = 1, \dots, n$}
    \Statex \hspace{\algorithmicindent} 1. Calculate $F[t] = \min_{0 \le \tau < t} \{ F[\tau] + \mathcal{C}(y_{(\tau+1):t}) + \beta \}$.
    \Statex \hspace{\algorithmicindent} 2. Let $\tau^* = \arg\min_{0 \le \tau < t} \{ F[\tau] + \mathcal{C}(y_{(\tau+1):t}) + \beta \}$.
    \Statex \hspace{\algorithmicindent} 3. Set $CP[t] = (CP[\tau^*], \tau^*)$.
    \State \textbf{Output:} The changepoint set stored in $CP[n]$.
\end{algorithmic}
\end{algorithm}

\subsubsection*{Pruned Exact Linear Time (PELT)}
The PELT method developed by \citet{killick2012} improves upon optimal partitioning by introducing an efficient pruning step into the optimal partitioning framework. This allows the algorithm to discard candidate changepoints that cannot possibly be part of a future optimal solution. The efficiency of PELT relies on the following pruning condition.\\

\noindent {\bf Pruning Condition}\\ 
{Assume that the cost function $\mathcal{C}$ satisfies the following inequality for some constant $K$ and for all $t < s < T$:
\begin{equation}
\label{eq:cost_cond}
\mathcal{C}(y_{(t+1):s}) + \mathcal{C}(y_{(s+1):T}) + K \le \mathcal{C}(y_{(t+1):T}).
\end{equation}
Then if, at time $s$, a previous changepoint candidate $t$ satisfies
\begin{equation}
\label{eq:prune_test}
F(t) + \mathcal{C}(y_{(t+1):s}) + K \ge F(s),
\end{equation}
it follows that at any future time $T > s$, $t$ can never be the optimal last changepoint prior to $T$. }

{From the statistical learning perspective, the cost function could be considered as the negative log-likelihood (where the condition holds if $K \le 0$) as explained in \citet{killick2012} written as 
\[
 \mathcal{C}(y_{(t+1):s}) =-\max_{\theta}\ell(\ThetaVec \mid y_{t+1},\cdots,y_s) 
\]
where $\ell(\ThetaVec \mid y_{t+1},\cdots,y_s)$ is given by \eqref{log-like}. The corresponding maximum likelihood estimation is obtained in Appendix \ref{sec:supp-derivatives}. 
By incorporating the BB1-GMM joint transition density into the segment cost, the proposed framework identifies structural changes in serial dependence, marginal distributions, or both.}

\begin{algorithm}
\caption{PELT Algorithm for the BB1-GMM Segmentation Criterion}
\label{alg:pelt}
\begin{algorithmic}[1]
    \State \textbf{Input:} A set of data of the form $(y_1, y_2, \dots, y_n)$ where $y_i \in \mathbb{R}$.
    \Statex \hspace{\algorithmicindent} A measure of fit $\mathcal{C}(\cdot)$ dependent on the data.
    \Statex \hspace{\algorithmicindent} A penalty constant $\beta$ which does not depend on the number or location of changepoints.
    \Statex \hspace{\algorithmicindent} A constant $K$ that satisfies inequality \eqref{eq:cost_cond}.
    \Statex
    \State \textbf{Initialise:} Let $n = \text{length of data}$, $F[0] \gets -\beta$, $CP[0] \gets \text{NULL}$, $R_1 \gets \{0\}$.
    \Statex
    \State \textbf{Iterate for $t = 1, \dots, n$}
    \Statex \hspace{\algorithmicindent} 1. Calculate $F[t] = \min_{\tau \in R_t} \{ F[\tau] + \mathcal{C}(y_{(\tau+1):t}) + \beta \}$.
    \Statex \hspace{\algorithmicindent} 2. Let $\tau' = \arg\min_{\tau \in R_t} \{ F[\tau] + \mathcal{C}(y_{(\tau+1):t}) + \beta \}$.
    \Statex \hspace{\algorithmicindent} 3. Set $CP[t] = (CP[\tau'], \tau')$.
    \Statex \hspace{\algorithmicindent} 4. Set $R_{t+1} = \{\tau \in R_t \cup \{t\} : F[\tau] + \mathcal{C}(y_{(\tau+1):t}) + K \le F[t]\}$.
    \Statex
    \State \textbf{Output:} The changepoint set stored in $CP[n]$.
\end{algorithmic}
\end{algorithm}

\smallskip

\section{Simulation Study}

The objective of this simulation study is to evaluate the performance of the BB1-PELT algorithm in a controlled stochastic environment. We analyze the algorithm's capability to obtain accurate parameter estimates as sample size increases and assess its robustness when the underlying dependency structure is under-specified using nested sub-families (Clayton and Gumbel) or a standard independent baseline. Unless otherwise specified, all results in this section are obtained from a Monte Carlo simulation consisting of $R=100$ iterations.

\subsection{Data Generation Process}

To simulate serially dependent time series with Mixture Normal marginals and copula-based dependence, we employ inverse transform sampling based on the conditional distribution method. We determine the transition density through the conditional distribution
\begin{equation}
    h(v \mid u) = \frac{\partial}{\partial u} C(u,v;\theta,\delta).
\end{equation}

The data generation procedure is summarized as follows:
\begin{enumerate}
    \item Generate an initial state $u_1 \sim \text{Uniform}(0,1)$ and obtain
    $y_1 = F^{-1}(u_1)$, where $F^{-1}$ denotes the quantile function of the Mixture Normal marginal distribution obtained numerically through root-finding.

    \item For each subsequent time point $t = 1, \ldots, n-1$, generate
    $w \sim \text{Uniform}(0,1)$.

    \item Obtain $v_{t+1}$ by numerically solving $w = h(v_{t+1} \mid u_t)$ for $v_{t+1}$.

    \item Compute the observation $ y_{t+1} = F^{-1}(v_{t+1})$.
\end{enumerate}

Let $\ThetaVec = (\pi, \mu_1, \mu_2, s_1, s_2, \theta, \delta)$ denote the unknown parameter vector. The specific parameter settings defining the alternating regimes for each simulation scenario are presented directly within the corresponding tables. We compute the resulting values of Kendall's $\tau$ for these regimes using equation~\eqref{eq:tau}.

\paragraph{Parameter Estimation Methodology}

Following the identification of segments by the PELT algorithm, we
estimate the seven parameters governing the joint transition density
using the Inference Functions for Margins (IFM) method
\citep{joe1996}. This two-stage procedure provides a computationally
efficient framework for parameter estimation:

\begin{enumerate}
\item \textbf{Marginal Estimation:}
For each segment, the EM algorithm estimates the mixture weight
\(\pi\), component means \(\mu_k\), and standard deviations \(s_k\)
under the working assumption of independence.

\item \textbf{Copula Estimation:}
The estimated marginal CDF transforms the observations into
pseudo-observations. Conditional on the estimated marginal parameters,
we estimate the BB1 copula parameters \((\theta,\delta)\) by numerically
maximizing the copula log-likelihood. The analytical score functions
and Hessian components used in this optimization appear in the
Supplementary Material.
\end{enumerate}

\subsection{Results and Discussion}
\paragraph{Parameter Estimation and Consistency}
To evaluate the consistency of the IFM estimator, we measure the root mean square error (RMSE) between the true simulated parameters and the maximum likelihood estimates obtained from $R=1000$ iterations. In both balanced ($\pi=0.5$) and unbalanced ($\pi=0.7$) mixture scenarios, the results demonstrate that the estimator is consistent, with RMSE values for all parameters decreasing as the sample size $N$ increases.

\begin{table}[H]
\centering
\small211
\caption{Parameter estimation results for the BB1 copula model under different parameter settings}
\label{tab:simulation_results}
\begin{tabular}{lllrrrrrrr}
\toprule
Setting & Sample Size & Metric & $\pi$ & $\mu_1$ & $\mu_2$ & $s_1$ & $s_2$ & $\theta$ & $\delta$ \\
\midrule
\multicolumn{10}{l}{\textbf{Setting 1:} $\pi=0.5$, $\theta=2$, $\delta=2$} \\

& True Value
& 
& 0.5000 & 0.4000 & 0.8000 & 0.2000 & 0.1000 & 2.0000 & 2.0000 \\

& 250
& Mean
& 0.4964 & 0.3969 & 0.7986 & 0.1956 & 0.0989 & 1.9928 & 2.0250 \\
&
& RMSE
& 0.0532 & 0.0314 & 0.0124 & 0.0216 & 0.0093 & 0.4752 & 0.2695 \\

& 500
& Mean
& 0.4999 & 0.3996 & 0.7995 & 0.1986 & 0.0993 & 1.9902 & 2.0167 \\
&
& RMSE
& 0.0388 & 0.0238 & 0.0088 & 0.0159 & 0.0066 & 0.3333 & 0.1903 \\

& 1000
& Mean
& 0.4985 & 0.3991 & 0.7995 & 0.1988 & 0.1000 & 1.9887 & 2.0118 \\
&
& RMSE
& 0.0280 & 0.0171 & 0.0062 & 0.0115 & 0.0047 & 0.2322 & 0.1355 \\

\addlinespace

\multicolumn{10}{l}{\textbf{Setting 2:} $\pi=0.7$, $\theta=3$, $\delta=3$} \\

& True Value
&
& 0.7000 & 0.4000 & 0.8000 & 0.2000 & 0.1000 & 3.0000 & 3.0000 \\

& 250
& Mean
& 0.6617 & 0.3839 & 0.7872 & 0.1897 & 0.1047 & 3.0058 & 3.0449 \\
&
& RMSE
& 0.0670 & 0.0306 & 0.0282 & 0.0204 & 0.0182 & 0.7436 & 0.5010 \\

& 500
& Mean
& 0.6690 & 0.3864 & 0.7904 & 0.1918 & 0.1051 & 2.9496 & 3.0639 \\
&
& RMSE
& 0.0514 & 0.0231 & 0.0197 & 0.0149 & 0.0129 & 0.5097 & 0.3559 \\

& 1000
& Mean
& 0.6731 & 0.3881 & 0.7917 & 0.1929 & 0.1046 & 2.9735 & 3.0313 \\
&
& RMSE
& 0.0396 & 0.0180 & 0.0147 & 0.0112 & 0.0096 & 0.3683 & 0.2438 \\

\bottomrule
\end{tabular}
\end{table}
\subsection{Detection with Varying Sample Size}

A critical requirement for any changepoint detection algorithm is consistency: as the number of observations $n$ within each segment increases, the probability of correctly identifying the true location of the break should approach unity. In the context of the BB1-PELT framework, this consistency is driven by the convergence of the maximum likelihood estimates ($\hat{\theta}, \hat{\delta}$) used in the cost function. As $n$ increases, the log-likelihood surface becomes more peaked, allowing the PELT algorithm to more clearly differentiate between a single segment and two segments with distinct tail parameters.

To evaluate detection performance, we use precision, recall, and the F1 Score, following the foundational evaluation framework of \citet{vanrijsbergen1979} and the formal classification metrics discussed by \citet{sokolova2009}. A true positive ($TP$) is defined as a detected changepoint that falls within a window of $k=10$ around the true changepoint location. The metrics are calculated as
\begin{equation}
    \text{Precision} = \frac{TP}{TP + FP}, \quad
    \text{Recall} = \frac{TP}{TP + FN}, \quad
    \text{F1 Score} = 2 \times
    \frac{\text{Precision} \times \text{Recall}}
    {\text{Precision} + \text{Recall}}.
\end{equation}
Higher precision indicates fewer false-positive detections, whereas higher recall indicates fewer missed true changepoints. A higher F1 Score reflects a more favorable balance between precision and recall. All three measures range from 0 to 1, with a value of 1 indicating perfect detection performance.

We evaluate the proposed framework under sample sizes $n=250$, $500$, and $1000$ to examine both parameter estimation accuracy and changepoint detection performance. Table~\ref{tab:simulation_results} summarizes the parameter estimation results of the BB1 copula model under different parameter settings. Across all scenarios, the estimated means remain close to the true parameter values, while the RMSE values decrease as the sample size increases, indicating that the estimation procedure is stable and asymptotically consistent.
Table~\ref{Tab:2} reports the changepoint detection performance of the BB1-PELT framework for scenarios with two changepoints separating three dependence regimes. The precision, recall, and F1 Score all improve as the sample size increases, demonstrating that larger samples enhance the accuracy and reliability of changepoint estimation.

From a computational perspective, under the representative baseline scenario with $N=500$ and two true changepoints at $\tau_1=200$ and $\tau_2=400$, a single simulation replication requires approximately $4.56$ minutes of elapsed time. This computation includes the implementation of our self-coded PELT algorithm in R on a computer equipped with an Intel Core Ultra 7 258V processor and $32$ GB of RAM.

\begin{table}[H]
\centering
\caption{Changepoint detection performance of the BB1--PELT framework
under different sample sizes}
\label{Tab:2}
\begin{threeparttable}
\begin{tabular}{cccrrr}
\toprule
Sample Size $N$
& True Changepoints
& Regime Sequence
& Precision
& Recall
& F1 Score \\
\midrule
250
& $(100,200)$
& $S_1 \rightarrow S_2 \rightarrow S_1$
& 0.9227
& 0.8350
& 0.8766 \\

500
& $(200,400)$
& $S_1 \rightarrow S_2 \rightarrow S_1$
& 0.9653
& 0.9750
& 0.9701 \\

1000
& $(400,800)$
& $S_1 \rightarrow S_2 \rightarrow S_1$
& 0.9701
& 0.9750
& 0.9726 \\
\bottomrule
\end{tabular}

\begin{tablenotes}[flushleft]
\footnotesize
\item \textit{Note:}
The dependence regimes are
$S_1=(\mu_1,\mu_2,\theta,\delta)$$=(0.56,1.12,3,1.0005)$ and
$S_2=(0.40,0.80,0.0005,3)$.
The remaining parameters are fixed at
$\pi=0.5$, $\sigma_1=0.1$, and $\sigma_2=0.2$.
\end{tablenotes}
\end{threeparttable}
\end{table}

\subsection{Model Robustness to Misspecification}
We evaluate the performance of the BB1 framework against its restricted sub-families (Clayton and Gumbel) and an IID baseline. This comparison determines whether a dual-parameter transition density is statistically necessary to identify breaks occurring in different parts of the dependency anatomy.

\subsection*{Model Robustness}
To further test the performance of the BB1 framework, we evaluate complex scenarios involving structural shifts in the tail dependency profile. While the standard robustness tests in Table \ref{tab:alternating_dependency} consider symmetric dependency magnitude shifts, we now explore cases where the tail anatomy itself is non-stationary.

\paragraph{Scenario 1: Tail Anatomy Inversion}
In this scenario, the process alternates between a lower-tail dominant regime $(\theta=5,\delta=2)$ and an upper-tail dominant regime $(\theta=2,\delta=5)$, representing a complete inversion of the tail dependence structure across segments.

\paragraph{Scenario 2: Mild Tail Anatomy Inversion}
The second scenario considers a weaker contrast in tail behavior, where the dependence structure alternates between $(\theta=5,\delta=3)$ and $(\theta=3,\delta=5)$. Compared with Scenario 1, the asymmetry between lower-tail and upper-tail dominance is less pronounced.

\paragraph{Scenario 3: Single Lower-Tail Parameter Shift}
The third scenario isolates changes in lower-tail dependence by allowing the parameter $\theta$ to alternate between 5 and 3 while holding the upper-tail parameter fixed at $\delta=5$. This setting evaluates the ability of the models to detect structural changes concentrated in the lower tail.

\paragraph{Scenario 4: Single Upper-Tail Parameter Shift}
The final scenario examines isolated shifts in upper-tail dependence by fixing the lower-tail parameter at $\theta=5$ while allowing the upper-tail parameter $\delta$ to alternate between 3 and 5. This setting assesses the sensitivity of the models to structural changes occurring primarily in the upper tail.

\begin{table}[H]
\centering
\footnotesize
\setlength{\tabcolsep}{3.2pt}
\renewcommand{\arraystretch}{0.92}
\begin{threeparttable}
\caption{Model robustness under alternating-state scenarios}
\label{tab:alternating_dependency}
\begin{tabular*}{\textwidth}{@{\extracolsep{\fill}}cccccccccc@{}}
\toprule
Regime & $\mu_1$ & $\mu_2$ & $\theta$ & $\delta$
& Model & $\beta$ & Prec. & Rec. & F1 \\
\midrule
\multirow{4}{*}{\makecell{$S_1$\\$S_2$\\$S_3$}}
& \multirow{4}{*}{\makecell{0.56\\0.40\\0.56}}
& \multirow{4}{*}{\makecell{1.12\\0.80\\1.12}}
& \multirow{4}{*}{\makecell{2\\0.0005\\2}}
& \multirow{4}{*}{\makecell{1.0005\\2\\1.0005}}
& BB1     & 3.5 & 0.9700 & 0.9700 & 0.9700 \\
& & & & & Clayton & 3.0 & 0.8491 & 0.9000 & 0.8738 \\
& & & & & Gumbel  & 3.0 & 0.7246 & 0.8550 & 0.7844 \\
& & & & & IID     & 2.5 & 0.4596 & 0.7400 & 0.5670 \\
\midrule
\multirow{4}{*}{\makecell{$S_1$\\$S_2$\\$S_3$}}
& \multirow{4}{*}{\makecell{0.56\\0.40\\0.56}}
& \multirow{4}{*}{\makecell{1.12\\0.80\\1.12}}
& \multirow{4}{*}{\makecell{3\\0.0005\\3}}
& \multirow{4}{*}{\makecell{1.0005\\3\\1.0005}}
& BB1     & 3.5 & 0.9653 & 0.9750 & 0.9701 \\
& & & & & Clayton & 3.0 & 0.6628 & 0.8550 & 0.7467 \\
& & & & & Gumbel  & 3.0 & 0.6525 & 0.8450 & 0.7364 \\
& & & & & IID     & 2.5 & 0.2597 & 0.6050 & 0.3634 \\
\midrule
\multirow{4}{*}{\makecell{$S_1$\\$S_2$\\$S_3$}}
& \multirow{4}{*}{\makecell{0.56\\0.40\\0.56}}
& \multirow{4}{*}{\makecell{1.12\\0.80\\1.12}}
& \multirow{4}{*}{\makecell{4\\0.0005\\4}}
& \multirow{4}{*}{\makecell{1.0005\\4\\1.0005}}
& BB1     & 3.5 & 0.9272 & 0.9550 & 0.9409 \\
& & & & & Clayton & 3.0 & 0.5543 & 0.7650 & 0.6429 \\
& & & & & Gumbel  & 3.0 & 0.5806 & 0.8100 & 0.6764 \\
& & & & & IID     & 2.5 & 0.2235 & 0.6000 & 0.3256 \\
\midrule
\multirow{4}{*}{\makecell{$S_1$\\$S_2$\\$S_3$}}
& \multirow{4}{*}{\makecell{0.56\\0.40\\0.56}}
& \multirow{4}{*}{\makecell{1.12\\0.80\\1.12}}
& \multirow{4}{*}{\makecell{5\\0.0005\\5}}
& \multirow{4}{*}{\makecell{1.0005\\5\\1.0005}}
& BB1     & 3.5 & 0.8910 & 0.9400 & 0.9148 \\
& & & & & Clayton & 3.0 & 0.5319 & 0.7500 & 0.6224 \\
& & & & & Gumbel  & 3.0 & 0.5219 & 0.7750 & 0.6237 \\
& & & & & IID     & 2.5 & 0.2028 & 0.5850 & 0.3012 \\
\midrule
\multirow{4}{*}{\makecell{$S_1$\\$S_2$\\$S_3$}}
& \multirow{4}{*}{\makecell{0.56\\0.40\\0.56}}
& \multirow{4}{*}{\makecell{1.12\\0.80\\1.12}}
& \multirow{4}{*}{\makecell{6\\0.0005\\6}}
& \multirow{4}{*}{\makecell{1.0005\\6\\1.0005}}
& BB1     & 3.5 & 0.8532 & 0.9300 & 0.8900 \\
& & & & & Clayton & 3.0 & 0.5017 & 0.7200 & 0.5914 \\
& & & & & Gumbel  & 3.0 & 0.5213 & 0.7950 & 0.6297 \\
& & & & & IID     & 2.5 & 0.1950 & 0.5800 & 0.2918 \\
\bottomrule
\end{tabular*}
\begin{tablenotes}[flushleft]
\scriptsize
\item Note: $n=500$, $\tau_1=200$, $\tau_2=400$, $\pi=0.5$,
$\sigma_1=0.1$, and $\sigma_2=0.2$.
\end{tablenotes}
\end{threeparttable}
\end{table}

\begin{figure}[H]
    \centering 
    \includegraphics[width=0.87\linewidth]{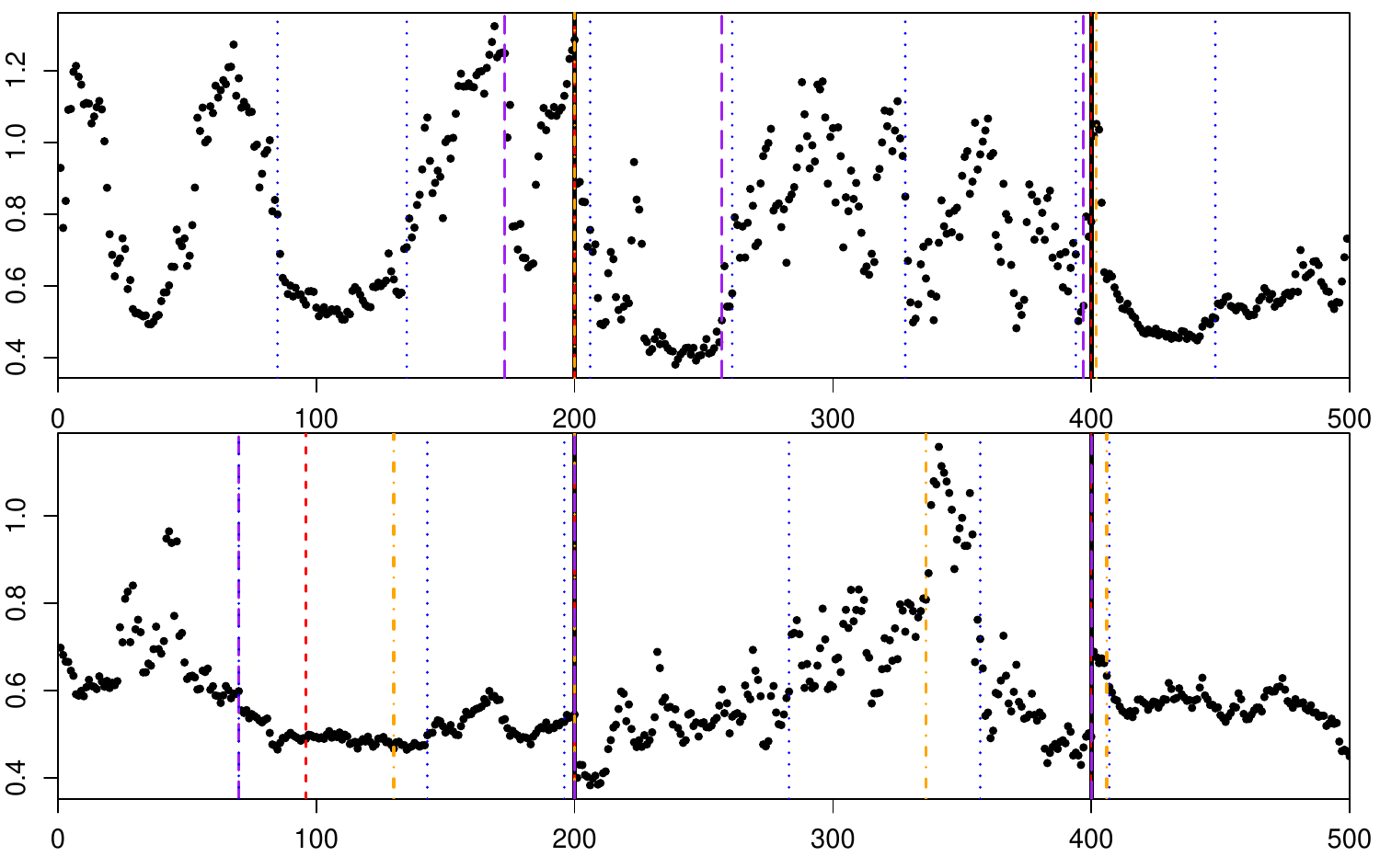}  
   \caption{
Representative realizations for Scenario 1 (top) and Scenario 2 (bottom). Solid black lines mark the true changepoints, while red dashed, yellow dotted, purple dashed, and blue dotted lines indicate changepoints detected by the BB1, Clayton, Gumbel, and IID PELT procedures, respectively.
}
\label{fig:Scenario_1_2}
\end{figure}



\begin{table}[H]
\centering
\footnotesize
\setlength{\tabcolsep}{3.2pt}
\renewcommand{\arraystretch}{0.92}
\begin{threeparttable}
\caption{Model robustness under tail-anatomy inversion scenarios}
\label{tab:tail_anatomy_combined}

\begin{tabular*}{\textwidth}{
@{\extracolsep{\fill}}
lcccccccccc
@{}
}
\toprule
Scenario & Regime & $\mu_1$ & $\mu_2$ & $\theta$ & $\delta$
& Model & $\beta$ & Prec. & Rec. & F1 \\
\midrule

\multirow{4}{*}{Inversion}
& \multirow{4}{*}{\makecell{$S_1$\\$S_2$\\$S_3$}}
& \multirow{4}{*}{\makecell{0.56\\0.40\\0.56}}
& \multirow{4}{*}{\makecell{1.12\\0.80\\1.12}}
& \multirow{4}{*}{\makecell{5\\2\\5}}
& \multirow{4}{*}{\makecell{2\\5\\2}}
& BB1     & 3.5 & 0.6474 & 0.5050 & 0.5674 \\
& & & & & & Clayton & 3.0 & 0.3652 & 0.5350 & 0.4341 \\
& & & & & & Gumbel  & 3.0 & 0.3241 & 0.4100 & 0.3620 \\
& & & & & & IID     & 2.5 & 0.1832 & 0.6000 & 0.2807 \\
\midrule

\multirow{4}{*}{Mild Inversion}
& \multirow{4}{*}{\makecell{$S_1$\\$S_2$\\$S_3$}}
& \multirow{4}{*}{\makecell{0.56\\0.40\\0.56}}
& \multirow{4}{*}{\makecell{1.12\\0.80\\1.12}}
& \multirow{4}{*}{\makecell{5\\3\\5}}
& \multirow{4}{*}{\makecell{3\\5\\3}}
& BB1     & 3.5 & 0.6257 & 0.5600 & 0.5910 \\
& & & & & & Clayton & 3.0 & 0.3323 & 0.5350 & 0.4100 \\
& & & & & & Gumbel  & 3.0 & 0.3731 & 0.4850 & 0.4217 \\
& & & & & & IID     & 2.5 & 0.1908 & 0.6200 & 0.2918 \\
\midrule

\multirow{4}{*}{Upper Tail}
& \multirow{4}{*}{\makecell{$S_1$\\$S_2$\\$S_3$}}
& \multirow{4}{*}{\makecell{0.56\\0.40\\0.56}}
& \multirow{4}{*}{\makecell{1.12\\0.80\\1.12}}
& \multirow{4}{*}{\makecell{5\\5\\5}}
& \multirow{4}{*}{\makecell{5\\3\\5}}
& BB1     & 3.5 & 0.7165 & 0.6950 & 0.7056 \\
& & & & & & Clayton & 3.0 & 0.3131 & 0.5150 & 0.3894 \\
& & & & & & Gumbel  & 3.0 & 0.4777 & 0.6950 & 0.5662 \\
& & & & & & IID     & 2.5 & 0.2039 & 0.6800 & 0.3137 \\
\midrule

\multirow{4}{*}{Lower Tail}
& \multirow{4}{*}{\makecell{$S_1$\\$S_2$\\$S_3$}}
& \multirow{4}{*}{\makecell{0.56\\0.40\\0.56}}
& \multirow{4}{*}{\makecell{1.12\\0.80\\1.12}}
& \multirow{4}{*}{\makecell{5\\3\\5}}
& \multirow{4}{*}{\makecell{5\\5\\5}}
& BB1     & 3.5 & 0.6906 & 0.6250 & 0.6562 \\
& & & & & & Clayton & 3.0 & 0.3528 & 0.5750 & 0.4373 \\
& & & & & & Gumbel  & 3.0 & 0.4572 & 0.6150 & 0.5245 \\
& & & & & & IID     & 2.5 & 0.2072 & 0.6900 & 0.3187 \\
\bottomrule
\end{tabular*}

\begin{tablenotes}[flushleft]
\scriptsize
\item Note: $n=500$, $\tau_1=200$, and $\tau_2=400$. Parameter entries correspond to regimes $S_1$, $S_2$, and $S_3$. The fixed parameters are $p=0.5$, $\sigma_1=0.1$, and $\sigma_2=0.2$.
\end{tablenotes}

\end{threeparttable}
\end{table}

Table~\ref{tab:tail_anatomy_combined} demonstrates that the BB1 copula consistently provides the strongest changepoint detection performance across all tail perturbation scenarios. In the inversion and mild inversion settings, where lower-tail and upper-tail dominance alternate simultaneously across regimes, the BB1 model substantially outperforms the Clayton and Gumbel copulas. This result reflects the ability of the BB1 specification to jointly capture both lower-tail and upper-tail dependence dynamics, whereas the single-tail copulas are inherently constrained to one-sided tail structures.

The performance gap narrows in the single-tail shift scenarios. When only the upper-tail parameter changes, the Gumbel copula performs better because it directly captures upper-tail dependence. Similarly, the Clayton copula performs relatively better under the lower-tail shift scenario because it captures lower-tail dependence. Nevertheless, both restricted copulas remain inferior to the BB1 specification because they cannot simultaneously accommodate dependence in the opposite tail, even when it remains unchanged.

The BB1 model achieves its strongest performance under the upper-tail shift scenario, attaining an F1 Score of 0.7056, suggesting that isolated one-sided tail changes are easier to identify than complete tail inversions. In contrast, the inversion scenarios yield lower F1 scores because simultaneous reversals in lower-tail and upper-tail dominance create more complex dependence transitions.
The IID benchmark consistently produces the weakest F1 Scores despite occasionally achieving moderate recall values. This pattern indicates that the IID model tends to over-segment the series, generating numerous false positives that inflate recall while substantially reducing precision. The visual results in Figures~\ref{fig:Scenario_1_2}--\ref{fig:Scenarios_3_4} further confirm that models lacking sufficient tail flexibility frequently misinterpret within-regime stochastic fluctuations as structural breaks.
}}
\begin{figure}[H]
    \centering
    \includegraphics[width=0.87\linewidth]{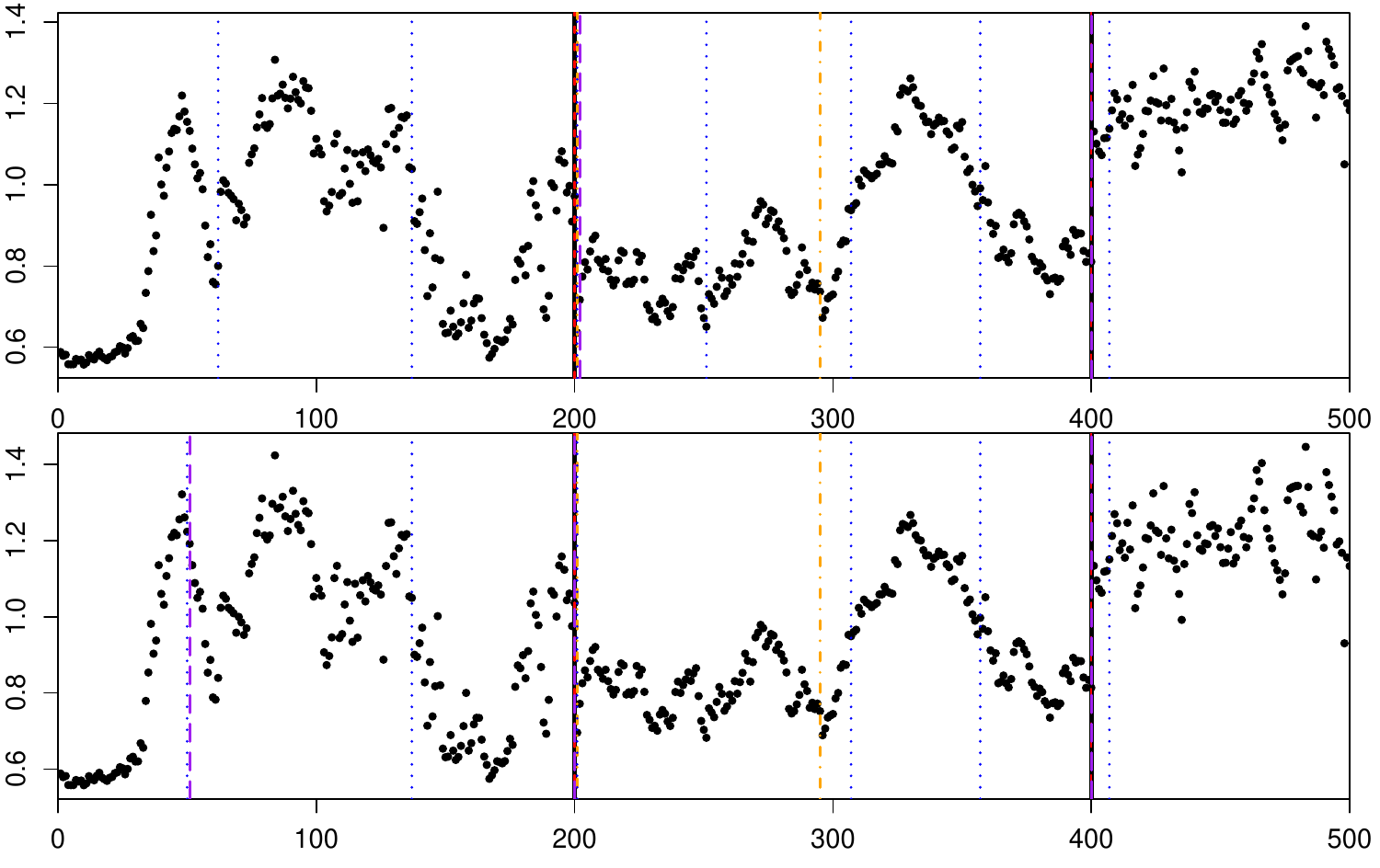}    
   
\caption{
Representative realizations for Scenario 3 (top) and Scenario 4 (bottom). Solid black lines mark the true changepoints, while red dashed, yellow dotted, purple dashed, and blue dotted lines indicate detections from the BB1, Clayton, Gumbel, and IID PELT procedures, respectively.
}
    \label{fig:Scenarios_3_4}
\end{figure}

The findings across these four cases suggest that while misspecified Archimedean models (Clayton and Gumbel) can detect shifts in dependency magnitude, they struggle significantly when the structural form of the dependency changes. The BB1-PELT framework provides a uniquely robust solution because it treats both tail parameters as distinct state variables, allowing it to detect "shape-shifts" in the joint distribution that simpler models interpret as random noise. The BB1 framework provides a uniquely robust solution because it treats both tail parameters as distinct state variables, allowing it to detect 'shape-shifts' that single-parameter models fail to differentiate from marginal volatility.

\paragraph{Cross-Family}
To further evaluate the adaptability of the BB1 framework, we conducted cross-family simulations in which the data were generated from pure Clayton (lower-tail) and pure Gumbel (upper-tail) dependence structures with parameters alternating between 2 and 5.

Table~\ref{tab:cross_family_combined} summarizes the resulting changepoint detection performance. When the data are generated from a Clayton copula, both the BB1 and Clayton models achieve excellent performance, with nearly identical F1 Scores of 0.9360 and 0.9369, respectively. In contrast, the Gumbel copula performs substantially worse because it lacks lower-tail dependence and therefore cannot adequately capture the dominant dependence structure of the simulated process.

A similar pattern is observed in the second panel of Table~\ref{tab:cross_family_combined} for the Gumbel-generated data. The BB1 model again achieves the strongest overall performance, with an F1 Score of 0.8529, while the Gumbel copula also performs competitively with an F1 Score of 0.7833. In contrast, the Clayton copula exhibits noticeably weaker performance because it cannot adequately represent upper-tail dependence. Across both settings, the IID benchmark consistently produces the weakest results, indicating that ignoring serial dependence leads to substantial over-segmentation and reduced detection accuracy.
The results demonstrate that the BB1 specification maintains strong robustness even when the underlying data-generating process belongs to a simpler one-sided tail copula family. This finding highlights the flexibility of the BB1 framework in adapting to both lower-tail and upper-tail dependence structures without substantial loss of detection accuracy.

\begin{figure}[H]
    \centering
    \includegraphics[width=0.87\linewidth]{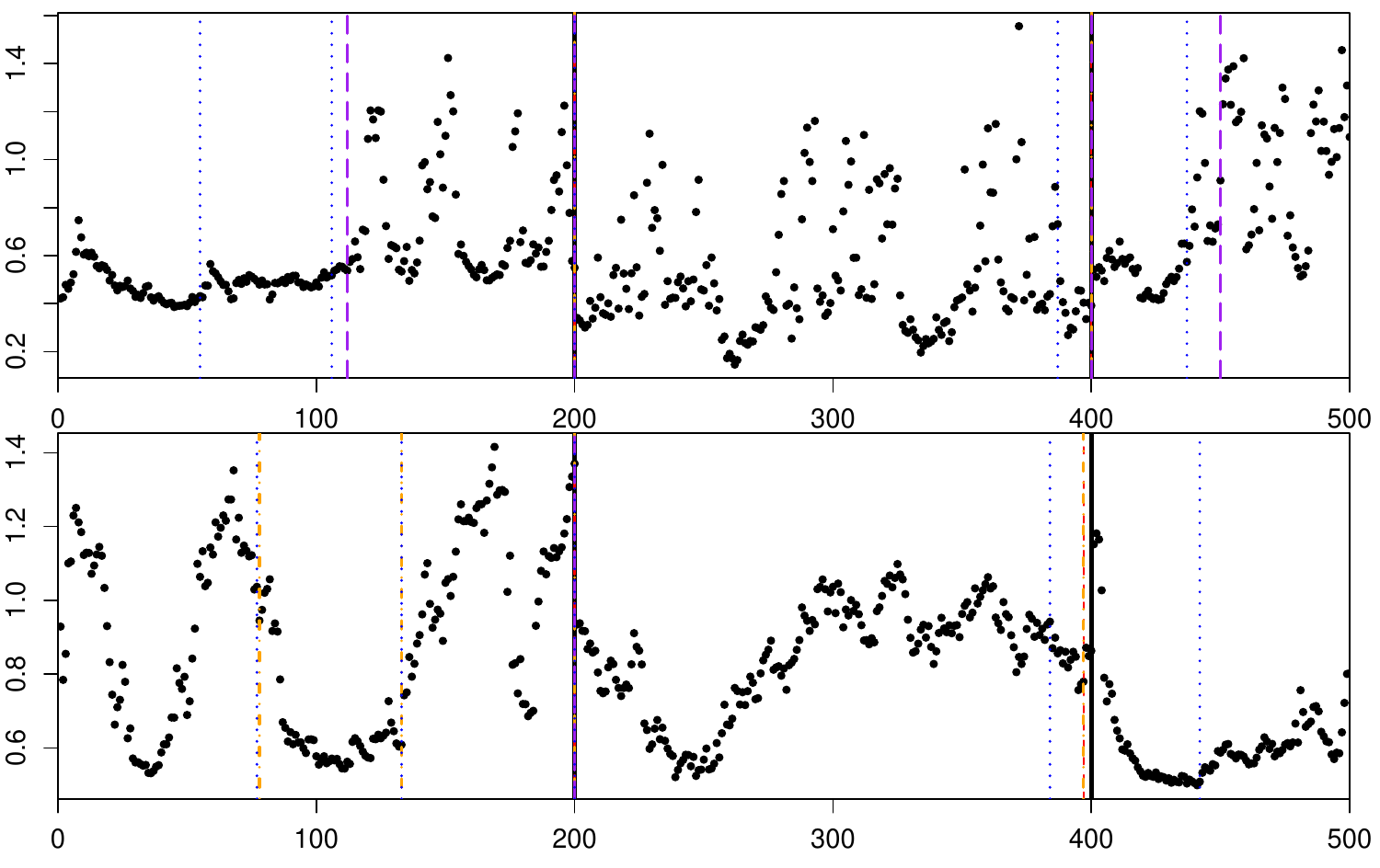}  
\caption{
Representative realizations under Clayton (top) and Gumbel (bottom) dependence. Solid black lines mark the true changepoints, while red dashed, yellow dotted, purple dashed, and blue dotted lines indicate detections from the BB1, Clayton, Gumbel, and IID PELT procedures, respectively.
}
    \label{fig:cross_family_realizations}
\end{figure}

Figure~\ref{fig:cross_family_realizations} further illustrates these dynamics. Under the Clayton dependence structure, the BB1 and Clayton models accurately identify the true changepoints at $\tau_1=200$ and $\tau_2=400$, whereas the Gumbel and IID models generate numerous false positives because they cannot adequately capture lower-tail dependence. Conversely, under the Gumbel dependence structure, the BB1 and Gumbel models successfully isolate the structural transitions, while the Clayton and IID specifications exhibit substantial over-segmentation due to their inability to model the dominant upper-tail dependence.

\begin{table}[H]
\centering
\small
\begin{threeparttable}
\caption{Cross-family changepoint detection performance under Clayton and Gumbel dependence structures}
\label{tab:cross_family_combined}

\begin{tabular}{lcccccccccc}
\toprule
Data & Regime & $\mu_1$ & $\mu_2$ & $\theta$ & $\delta$
& Model & $\beta$
& Precision & Recall & F1 Score \\
\midrule

\multirow{4}{*}{Clayton} 
&  \multirow{4}{*}{\makecell[c]{$S_1$\\$S_2$\\$S_3$}}
&  \multirow{4}{*}{\makecell[c]{$0.56$\\$0.40$\\$0.56$}}
& \multirow{4}{*}{\makecell[c]{1.12\\0.80\\1.12}}
& \multirow{4}{*}{\makecell[c]{5\\2\\5}}
& \multirow{4}{*}{\makecell[c]{--\\--\\--}}
& BB1      & 3.5 & 0.9223 & 0.9500 & 0.9360 \\
& & & & & & Clayton & 3.0 & 0.9104 & 0.9650 & 0.9369 \\
& & & & & & Gumbel  & 3.0 & 0.3472 & 0.5000 & 0.4098 \\
& & & & & & IID     & 2.5 & 0.3266 & 0.7250 & 0.4503 \\
\midrule

\multirow{4}{*}{Gumbel}
&  \multirow{4}{*}{\makecell[c]{$S_1$\\$S_2$\\$S_3$}}
&  \multirow{4}{*}{\makecell[c]{$0.56$\\$0.40$\\$0.56$}}
& \multirow{4}{*}{\makecell[c]{1.12\\0.80\\1.12}}
& \multirow{4}{*}{\makecell[c]{--\\--\\--}}
& \multirow{4}{*}{\makecell[c]{5\\2\\5}}
& BB1      & 3.5 & 0.8507 & 0.8550 & 0.8529 \\
& & & & & & Clayton & 3.0 & 0.4551 & 0.7350 & 0.5621 \\
& & & & & & Gumbel  & 3.0 & 0.7718 & 0.7950 & 0.7833 \\
& & & & & & IID     & 2.5 & 0.2463 & 0.5900 & 0.3476 \\
\bottomrule

\end{tabular}

\begin{tablenotes}
\footnotesize
\item Note:
The sample size is $n=500$, with true changepoints at $\tau_1=200$ and $\tau_2=400$. Columns correspond to dependence regimes $S_1$, $S_2$, and $S_3$, respectively. Static parameters are fixed at $p=0.5$, $\sigma_1=0.1$, and $\sigma_2=0.2$.
\end{tablenotes}
\end{threeparttable}
\end{table}

\paragraph{Adaptability to single-tail dependence}
The flexibility of the BB1 model lies in its ability to reduce to its sub-families when the data exhibit only one-sided tail dependence. An examination of the BB1 parameter estimates $(\hat{\theta}, \hat{\delta})$ obtained from the cross-family simulations confirms this property. As shown in Table~\ref{tab:bb1_combined_est}, the model correctly identifies single-tail dependence by driving the redundant parameter toward its theoretical boundary. Specifically, $\hat{\delta}$ approaches its lower boundary value of $1.0$ for Clayton-generated data, while the lower-tail dependence parameter $\hat{\theta}$ approaches its lower boundary value of $0.0$ for Gumbel-generated data.

\begin{table}[H]
\centering
\caption{Exemplar BB1 parameter estimates under Clayton and Gumbel dependence structures}
\label{tab:bb1_combined_est}
\tabcolsep=10pt
\begin{tabular}{llccccc}
\toprule
Data & Regime & Start & End & $\hat{\theta}$ & $\hat{\delta}$ & $\hat{\tau}$ \\
\midrule
Clayton & 1 & 1   & 200 & 1.5879 & 1.1741 & 0.5710 \\
Clayton & 2 & 201 & 400 & 2.7567 & 1.0010 & 0.5177 \\
Clayton & 3 & 401 & 500 & 1.6484 & 1.2317 & 0.5836 \\
\midrule
Gumbel & 1 & 1   & 200 & 0.0938 & 2.5198 & 0.6282 \\
Gumbel & 2 & 201 & 400 & 0.0010 & 1.6399 & 0.3566 \\
Gumbel & 3 & 401 & 500 & 0.0010 & 2.7557 & 0.6364 \\
\bottomrule
\end{tabular}
\end{table}

\paragraph{Robustness to Marginal Misspecification}
Table \ref{tab:marginal_robustness_7} evaluates the robustness of the proposed framework under marginal misspecification. When the true data follow a standard Normal distribution, the over-parameterized BB1-Mixture Normal model still achieves strong detection performance, with only a minor reduction relative to the correctly specified BB1-Normal model. This indicates that moderate over-parameterization does not substantially impair changepoint detection.

In contrast, when the true data follow a Mixture Normal distribution, the under-parameterized BB1-Normal model exhibits a dramatic decline in performance, particularly in recall and F1 Score. The standard Normal marginal fails to capture the multimodality and heterogeneity of the data, causing the dependence shifts to be obscured. These results highlight that under-specifying the marginal distribution is considerably more harmful than over-specifying it, and they confirm the importance of flexible GMM marginals within the BB1-PELT framework.

\begin{table}[H]
\centering
\small
\scalebox{0.9}{
\begin{threeparttable}
\caption{Marginal Robustness under Normal and Mixture Normal Marginals}
\label{tab:marginal_robustness_7}
\begin{tabular}{llcccc lccc}
\toprule
Data Type & Regime 
& $\mu_1$ & $\mu_2$ & $\theta$ & $\delta$
& Model & Precision & Recall & F1 Score \\
\midrule

\multirow{3}{*}{Normal}
& $S_1$ & 0.80 & --   & 3      & 1.0005
& BB1-Mixture Normal & 0.9652 & 0.9700 & 0.9676 \\

& $S_2$ & 0.40 & --   & 0.0005 & 3
& BB1-Normal & 0.9950 & 1.0000 & 0.9975 \\

& $S_3$ & 0.80 & --   & 3      & 1.0005
&  &  &  &  \\

\midrule

\multirow{3}{*}{Mixture Normal}
& $S_1$ & 0.56 & 1.12 & 3      & 1.0005
& BB1-Mixture Normal & 0.9653 & 0.9750 & 0.9701 \\

& $S_2$ & 0.40 & 0.80 & 0.0005 & 3
& BB1-Normal & 0.4091 & 0.1350 & 0.2030 \\

& $S_3$ & 0.56 & 1.12 & 3      & 1.0005
&  &  &  &  \\
\bottomrule
\end{tabular}
\begin{tablenotes}
\footnotesize
\item \textbf{Note:} The time series ($n=500$) changes between states every 200 observations, with true changepoints at $\tau_1=200$ and $\tau_2=400$. For the normal setting, the static parameter $\sigma=0.1$ is maintained throughout. For the mixture normal setting, the static parameters $\pi=0.5$, $\sigma_1=0.1$, and $\sigma_2=0.2$ are maintained throughout.
\end{tablenotes}
\end{threeparttable}}
\end{table}

\subsection{Empirically Calibrated Simulation}
This simulation setting uses parameter values calibrated from the empirical
financial series to assess the proposed method when both marginal behavior
and serial dependence change across regimes. Unlike the preceding cases,
which isolate changes in the dependence structure while holding the
marginal distributions fixed, this design allows simultaneous shifts in
mixture parameters and copula-based transition dependence. The parameter
values are not intended to represent the true data-generating parameters
of the observed asset returns, but instead define a representative
three-regime process consisting of a low-volatility growth period, a
high-volatility stress period with negative location shifts, and a
stabilization period. The parameter settings are reported in
Table~\ref{tab:empirical_sim_params}, and the corresponding detection
results are summarized in Table~\ref{tab:empirical_sim_results}.

\begin{table}[H]
\centering
\small
\begin{threeparttable}
\caption{Empirically Approximated Data Generation Parameters}
\label{tab:empirical_sim_params}
\begin{tabular*}{\textwidth}{@{\extracolsep{\fill}}lcccccccc}
\toprule
Regime & Phase & $p$ & $\mu_1$ & $\mu_2$ & $\sigma_1$ & $\sigma_2$ & $\theta$ & $\delta$ \\
\midrule
1 & Bull Drift & 0.534 & 0.005 & 0.012 & 0.064 & 0.014 & 3.000 & 1.001 \\
2 & Bear Crash & 0.918 & -0.023 & -0.015 & 0.025 & 0.065 & 0.001 & 3.000 \\
3 & Stabilization & 0.228 & -0.005 & 0.004 & 0.043 & 0.012 & 3.000 & 1.001 \\
\bottomrule
\end{tabular*}
\begin{tablenotes}
\footnotesize
\item \textbf{Note:} Dependency structure alternates within the Rotated BB1 $270^\circ$ family (Family 27), simulating transitions between lower-tail and upper-tail inverted asymmetries.
\end{tablenotes}
\end{threeparttable}
\end{table}

\begin{table}[H]
\centering
\small
\begin{threeparttable}
\caption{Model Robustness: Empirically Approximated Macroeconomic Cycle}
\label{tab:empirical_sim_results}
\begin{tabular*}{\textwidth}{@{\extracolsep{\fill}}lcccc}
\toprule
Model & $\beta$ & Precision & Recall & F1 Score \\
\midrule
BB1 & 3.5 & 0.9384 & 0.9900 & 0.9635 \\
Gumbel & 3.0 & 0.9078 & 0.9850 & 0.9448 \\
Clayton & 3.0 & 0.8899 & 0.9700 & 0.9282 \\
IID & 2.5 & 0.8294 & 0.8750 & 0.8516 \\
\bottomrule
\end{tabular*}
\begin{tablenotes}
\footnotesize
\item \textbf{Note:} Simulated time series ($n=600$) with true changepoints at $\tau_1=200, \tau_2=400$. 
\end{tablenotes}
\end{threeparttable}
\end{table}

The empirically calibrated simulation exhibits different characteristics from the preceding isolated dependence scenarios. In this setting, the
transition into Regime 2 involves simultaneous changes in the marginal
and dependence structures, including a negative location shift
$(\mu_1=-0.023)$ and an increase in one mixture-scale component
$(\sigma_2=0.065)$. These marginal changes provide a strong signal for
changepoint detection. As a result, even the IID baseline identifies the
general locations of the structural breaks, with an F1 score of 0.8516.

The Clayton and Gumbel copula models further improve the detection
performance, with F1 scores of 0.9282 and 0.9448, respectively. However,
these copulas are less flexible in representing the alternating tail
asymmetry imposed by the data-generating process. The BB1-based PELT method achieves the best performance, with a precision of 0.9384, a recall of 0.9900, and an F1 score of 0.9635. These results suggest that marginal shifts play an important role in detecting major regime changes, while flexible copula-based dependence modeling further improves changepoint localization and reduces false detections.

\section{Real Data Analysis}

We consider three financial return series: daily S\&P 500 returns and BTC-USD returns. These series represent equity  and cryptocurrency markets, each of which may exhibit distinct forms of serial dependence and asymmetric tail behavior. They also span major episodes of market stress, during which structural changes in dependence may occur. The S\&P 500 index covers historical and recent crisis periods, including the Dot-com crash, the 2008 Global Financial Crisis, the COVID-19 pandemic, and inflationary shocks. BTC-USD returns provide a major benchmark for cryptocurrency markets. We apply the BB1-GMM PELT framework to identify structural changes in serial dependence across these contrasting market environments.

Model selection is based on the information criteria AIC and BIC, where smaller values indicate a better balance between model fit and model complexity. In particular, BIC imposes a stronger penalty on model complexity and is therefore more conservative in selecting structural breaks and dependence regimes.

The BB1 copula is compared with the Clayton copula, Gumbel copula, and an independent (IID) benchmark to evaluate the importance of modeling asymmetric dependence structures. A two-component GMM is adopted for the marginal distributions to accommodate heavy tails and latent heterogeneity commonly observed in financial returns. For each detected regime, the empirical Kendall's $\tau$ is reported to summarize the strength and direction of dependence within the segmented period. Daily returns are defined as
\[
r_t = \log\left(\frac{P_t}{P_{t-1}}\right)\times 100,
\]
where $P_t$ denotes the closing price at time $t$.

\subsection{Case I: S\&P 500}

To investigate the stability of dependence structures across different economic environments, the S\&P 500 data are divided into two subperiods: (i) 2007--2013, covering the Global Financial Crisis and the subsequent recovery period, and (ii) 2019--2025, covering the COVID-19 pandemic and the post-pandemic inflationary period.

\begin{figure}[H]
    \centering
    \begin{subfigure}[t]{0.48\textwidth}
        \centering
        \includegraphics[width=\linewidth]{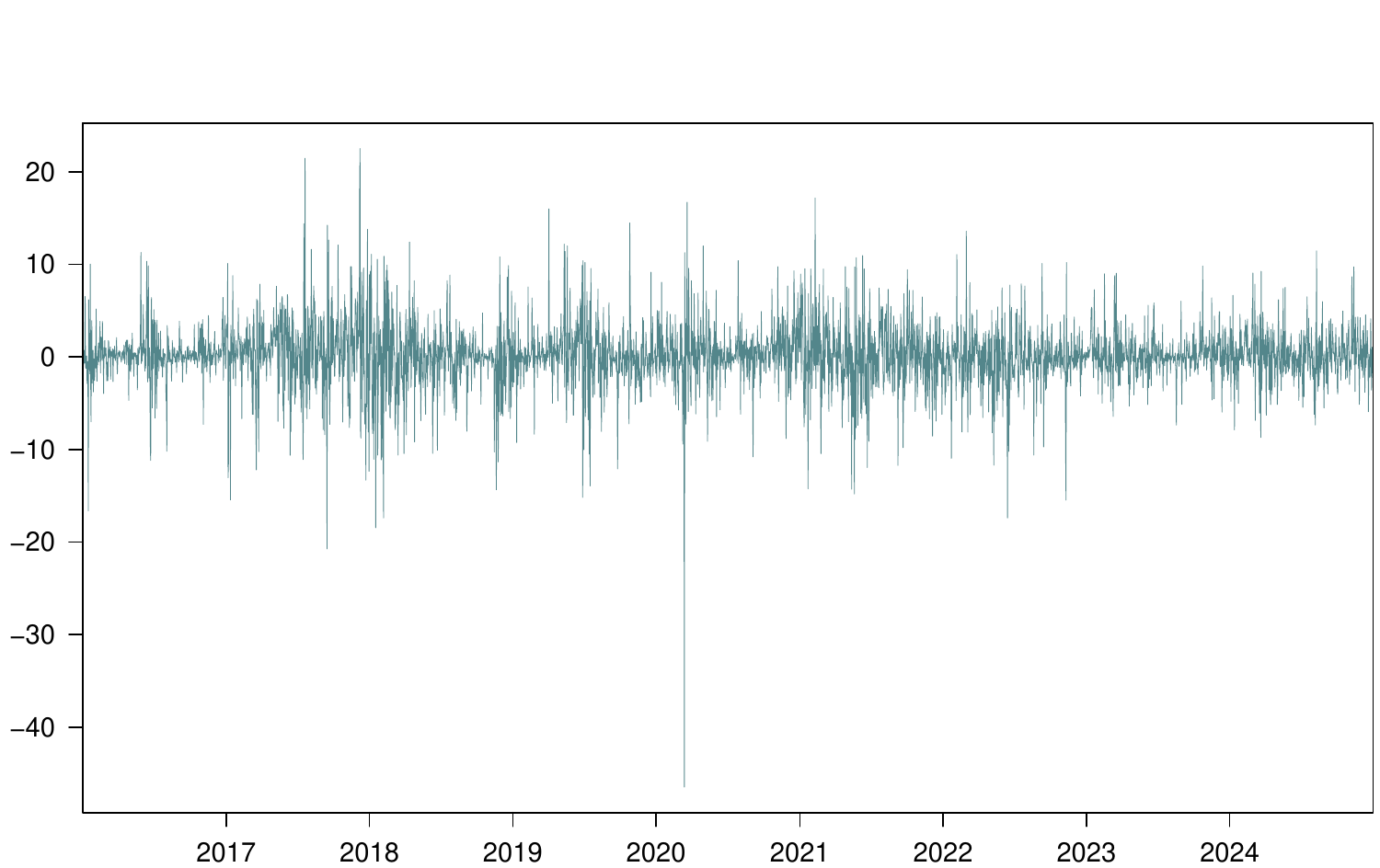}
        \caption{2007-2013}
        \label{fig:sp500_hist}
    \end{subfigure}
    \hfill
    \begin{subfigure}[t]{0.48\textwidth}
        \centering
        \includegraphics[width=\linewidth]{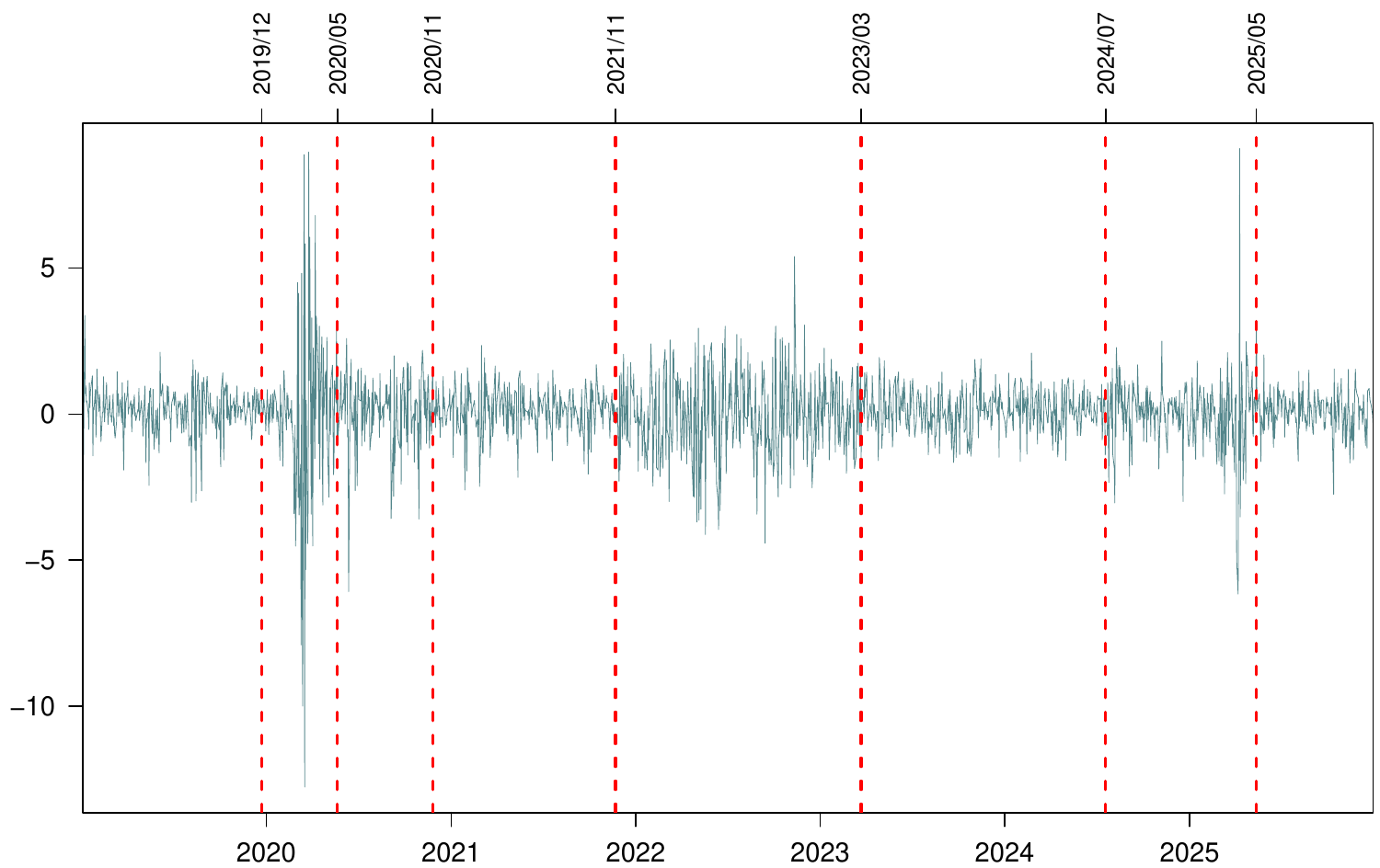}
        \caption{2019-2025}
        \label{fig:sp500_recent}
    \end{subfigure}
    \caption{Detected changepoints in S\&P 500 returns during
    2007-2013 and 2019-2025. Dashed red lines indicate changepoints
    detected by the BB1-PELT method.}
    \label{fig:sp500_combined}
\end{figure}

Table~\ref{tab:sp500_all_regimes} and Figure~\ref{fig:sp500_combined} reveal that the dependence structure of the S\&P 500 evolves substantially over both the 2007--2013 and 2019--2025 periods. Empirical Kendall's $\tau$ plays a central role because it directly summarizes the strength and direction of dependence within each detected regime. Since the proposed BB1-PELT framework aims to identify structural changes in dependence, rather than only changes in marginal volatility or mean behavior, shifts in $\tau$ provide a natural indicator of regime transitions.

During crisis periods, the empirical Kendall's $\tau$ becomes substantially more negative, indicating stronger serial dependence between consecutive returns. For example, the regime spanning the 2008 global financial crisis (2007-06-05 to 2008-06-13) exhibits $\tau=-0.1061$, while the second crisis period (2019-12-23 to 2020-05-21) shows an even stronger dependence level with $\tau=-0.2024$. 
The S\&P 500 market triggered circuit breakers four times in March 2020 (March 9, 12, 16, and 18) after falling by 7\%, reflecting the extreme market volatility associated with the COVID-19 pandemic.
The returns display pronounced oscillations between positive and negative movements, indicating stronger negative serial dependence. These fluctuations suggest that the serial dependence structure of consecutive returns changes substantially during periods of systemic stress, with crisis regimes characterized by stronger negative dependence.
Conversely, relatively stable market regimes display weaker dependence, with $\tau$ values closer to zero. In the recent sample, Regimes 5 and 6 (Nov 2021 to July 2024) even exhibit slightly positive dependence, suggesting temporary stabilization and weaker downside clustering during the post-pandemic recovery period. The subsequent return to negative $\tau$ values in Regimes 7 and 8 indicates another dependence regime transition.

\paragraph{CUSUM Benchmark Comparison}

Following \citet{dong2019}, we apply a residual-based CUSUM test to GARCH-filtered residuals as a benchmark procedure. Since financial return series commonly exhibit conditional heteroskedasticity and heavy-tailed behavior, GARCH filtering reduces volatility clustering and provides a more appropriate benchmark than applying CUSUM directly to the raw returns. However, the CUSUM framework primarily targets structural changes in the marginal mean and variance dynamics of the filtered series, whereas the proposed BB1-GMM PELT framework detects changes in serial dependence between consecutive returns. The BIC criterion selects no structural breaks in either the standardized residuals or the squared standardized residuals after GARCH filtering, suggesting that the filtered series remains relatively stable in terms of marginal mean and variance behavior, while the proposed framework captures changes in the serial dependence structure.

\begin{table}[H]
\centering
\begin{threeparttable}
\caption{\small BB1 Regimes for the S\&P 500 across Historical and Recent Periods}
\label{tab:sp500_all_regimes}
\vspace{-0.3cm}
\footnotesize
\renewcommand{\arraystretch}{0.9}
\setlength{\tabcolsep}{8pt}
\begin{tabular}{ccccr}
\toprule
Period & Regime & Start Date & End Date & Estimated Kendall's $\tau$ \\
\midrule
\multirow{7}{*}{2007--2013}
& 1 & 2007-01-04 & 2007-06-05 & $-0.0549$ \\
& 2 & 2007-06-05 & 2008-06-13 & $-0.1061$ \\
& 3 & 2008-06-13 & 2009-06-08 & $-0.0991$ \\
& 4 & 2009-06-08 & 2010-09-08 & $-0.0206$ \\
& 5 & 2010-09-08 & 2011-05-25 & $-0.0307$ \\
& 6 & 2011-05-25 & 2011-12-01 & $-0.0148$ \\
& 7 & 2011-12-01 & 2013-12-30 & $-0.0316$ \\
\midrule
\multirow{8}{*}{2019--2025}
& 1 & 2019-01-03 & 2019-12-23 & $-0.0124$ \\
& 2 & 2019-12-23 & 2020-05-21 & $-0.2024$ \\
& 3 & 2020-05-21 & 2020-11-25 & $-0.0923$ \\
& 4 & 2020-11-25 & 2021-11-22 & $-0.0279$ \\
& 5 & 2021-11-22 & 2023-03-23 & $0.0026$ \\
& 6 & 2023-03-23 & 2024-07-19 & $0.0528$ \\
& 7 & 2024-07-19 & 2025-05-13 & $-0.0394$ \\
& 8 & 2025-05-13 & 2025-12-30 & $-0.0248$ \\
\bottomrule
\end{tabular}

\begin{tablenotes}
\footnotesize
\item Note: The CUSUM benchmark identifies no significant breakpoints over the same periods.
\end{tablenotes}
\end{threeparttable}
\end{table}

\subsection{Case II: Bitcoin (BTC-USD)}

BTC-USD denotes the Bitcoin/U.S. dollar trading pair, representing the price of one Bitcoin quoted in U.S. dollars. The analysis of BTC-USD returns from 2016 to 2024 provides a useful evaluative context for the proposed framework. Cryptocurrency markets are characterized by high volatility, abrupt structural changes, and evolving dependence dynamics, making them suitable for assessing changepoint detection performance. Related studies on cryptocurrency risk forecasting include \citet{chen2025}, who develop a nonlinear semiparametric framework for forecasting value-at-risk and expected shortfall.

\begin{figure}[H]
    \centering
    \includegraphics[width=0.75\linewidth]{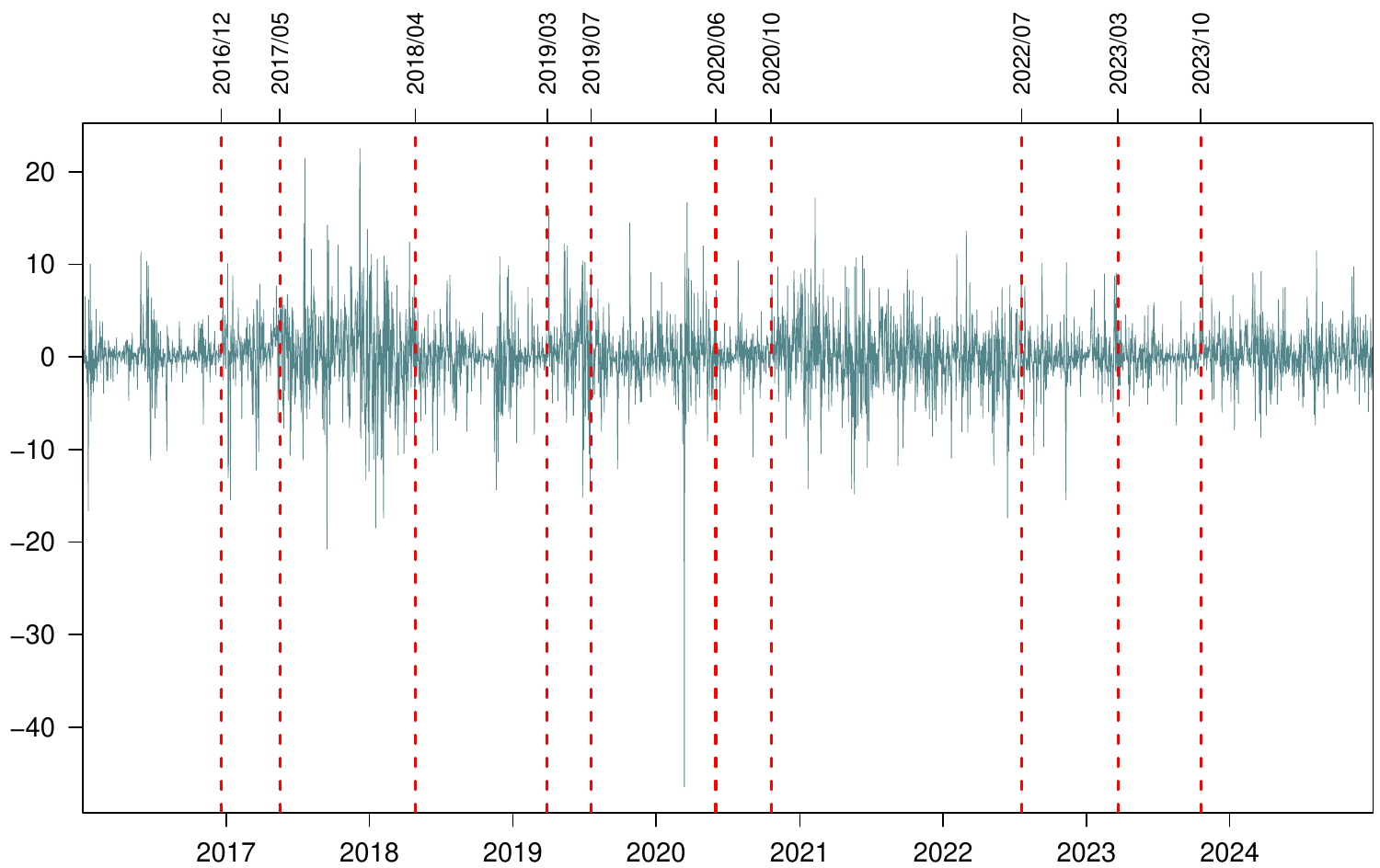}
\caption{Detected changepoints in Bitcoin (BTC-USD) log returns (2016--2024), overlaid with major cryptocurrency market events. The changepoints detected by the BB1-PELT method are highlighted.}
    \label{fig:btc_recent}
\end{figure}

Frequent shifts in the serial dependence of BTC-USD returns emerge from Table~\ref{tab:btc_regimes} and Figure~\ref{fig:btc_recent}, underscoring the rapidly changing dynamics of cryptocurrency market. Most regimes present negative Kendall's $\tau$ values, suggesting reversal-type serial dependence between consecutive returns. 
The strongest negative dependence occurs during Regime 7 (2020-06-01 to 2020-10-20) with $\tau=-0.1877$, corresponding to the highly volatile period following the initial COVID-19 market disruption and the rapid recovery phase in cryptocurrency markets. Another notable regime is Regime 10 (2023-03-22 to 2023-10-19), where $\tau=-0.1121$, indicating renewed instability and stronger short-term reversals in BTC-USD returns.

In contrast, Regimes 2 and 3 reveal weak positive dependence, corresponding to the rapid Bitcoin bull market during 2017. This pattern suggests temporary persistence in consecutive returns during sustained upward market movements. The results reveal substantial changes in the serial dependence structure of Bitcoin returns across market conditions, highlighting the effectiveness of the BB1-PELT framework in detecting dependence regime changes in cryptocurrency time series.

As an additional benchmark analysis, we apply a residual-based CUSUM procedure to GARCH models with Student-$t$ and skewed Student-$t$ innovations. Under both distributional assumptions, the BIC does not identify any structural breaks in either the standardized residuals or the squared standardized residuals after volatility filtering. This finding indicates that the detected regimes are primarily associated with changes in serial dependence rather than with instability in the marginal mean or variance dynamics.

\begin{table}[H]
\centering
\small
\caption{Bitcoin (BTC-USD) BB1 Regimes (2016--2024)}
\label{tab:btc_regimes}
\tabcolsep=12pt
\begin{tabular}{cccr}
\toprule
Regime & Start Date & End Date & Estimated Kendall's $\tau$\\ \midrule
1 & 2016-01-02 & 2016-12-20 & $-0.0952$ \\
2 & 2016-12-20 & 2017-05-18 & $0.0298$  \\
3 & 2017-05-18 & 2018-04-28 & $0.0165$  \\
4 & 2018-04-28 & 2019-03-30 & $-0.0833$ \\
5 & 2019-03-30 & 2019-07-19 & $-0.0489$ \\
6 & 2019-07-19 & 2020-06-01 & $-0.0196$ \\
7 & 2020-06-01 & 2020-10-20 & $-0.1877$ \\
8 & 2020-10-20 & 2022-07-20 & $-0.0121$ \\
9 & 2022-07-20 & 2023-03-22 & $-0.0260$ \\
10 & 2023-03-22 & 2023-10-19 & $-0.1121$ \\
11 & 2023-10-19 & 2024-12-31 & $-0.0435$ \\ \bottomrule
\end{tabular}
\begin{tablenotes}
\footnotesize
\item Note: The CUSUM benchmark does not identify any significant breakpoints over the same period.
\end{tablenotes}
\end{table}

\subsection{Summary of Empirical Findings}

The empirical analysis demonstrates that the proposed BB1-GMM PELT framework effectively identifies structural changes in serial dependence across diverse financial markets, including equity and cryptocurrency returns. The detected changepoints closely align with major economic and financial events such as the Dot-com crash, the 2008 Global Financial Crisis, the COVID-19 pandemic, and recent inflationary and geopolitical shocks. Across the S\&P 500 and BTC-USD return series, the estimated Kendall's $\tau$ values vary substantially across regimes, indicating that serial dependence changes considerably under different market conditions. In particular, crisis periods are frequently associated with stronger dependence patterns and more pronounced regime transitions. Compared with classical benchmarks such as CUSUM procedures applied to GARCH-filtered residuals, the proposed framework identifies additional dependence-driven structural changes that are not fully explained by shifts in marginal mean or volatility dynamics. These findings highlight the usefulness of the BB1-GMM PELT approach for modeling complex and evolving dependence structures in financial time series.

\section{Conclusion}

{This study develops a framework for multiple structural change detection in mixture Gaussian time series with nonlinear dependence feature by integrating rotated BB1 copula Markov models with the PELT algorithm.} The framework combines two-parameter BB1 copulas, their rotated forms for positive and negative serial dependence, and Gaussian mixture marginals to identify structural changes in marginal characteristics, serial association, and asymmetric tail dependence. {The corresponding MLE is obtained for the further PELT algorithm.}

The proposed approach reduces the computational burden associated with exhaustive searches over multiple changepoint configurations while obtaining the global minimizer of the specified penalized segmentation objective. {The maximum likelihood based PELT pruning mechanism} provides expected linear computational complexity under the stated conditions, making the procedure suitable for long time series and extensive simulation studies. The simulation results show that the BB1-GMM PELT procedure generally achieves higher precision, recall, and F1 scores than procedures based on Clayton, Gumbel, and IID specifications, particularly when the dependence structure changes across regimes.

Applications to the S\&P 500 and BTC-USD return series show that the proposed framework identifies economically meaningful dependence regimes associated with major financial and economic events. The BB1-GMM PELT approach complements CUSUM procedures based on GARCH-filtered residuals by identifying structural changes in serial dependence beyond changes in the conditional mean and volatility. These findings establish the framework as a computationally feasible method for detecting evolving dependence regimes in complex financial time series.
 This distinction suggests that changes in serial and tail dependence provide additional information about market transitions that conventional marginal diagnostics may overlook. The framework therefore offers a flexible tool for uncovering evolving dependence structures and interpreting regime changes in financial time series.
 
A useful practical implication is that the detected changepoints provide an empirical basis for determining the number and timing of regimes before estimating threshold, Markov-switching, or other regime-switching models. Because these models often require researchers to specify the number of regimes in advance, the proposed framework can serve as a data-driven preliminary step that reduces reliance on arbitrary regime selection. This feature makes the method particularly valuable for econometricians and practitioners who seek to construct interpretable regime-dependent models from financial and economic time series.

An important extension of the proposed framework is the detection of structural changes in cross-asset dependence. Future research may extend the current copula-based mixture modeling framework to multivariate settings, allowing for the joint analysis of dependence dynamics across multiple financial assets. Such an extension would provide additional opportunities for identifying evolving dependence structures, detecting regime transitions, and characterizing complex patterns in financial markets.

\section*{Acknowledgements}

Li-Hsien Sun and Cathy W. S. Chen receive support from the National Science and Technology Council, Taiwan, under Grant No. NSTC 115-2123-M-035-001.

\section*{Data Availability}

The financial time series analyzed in this study are publicly available from Yahoo Finance at \url{https://finance.yahoo.com/}.

\section*{Declaration of Generative AI Use}

During the preparation of this work, the authors used ChatGPT, developed by OpenAI, solely to support English-language editing and improve the clarity and readability of the manuscript. The authors critically reviewed and revised all AI-generated output and take full responsibility for the content of the published article.

\begin{appendix}


\addcontentsline{toc}{chapter}{Appendices}
\setcounter{section}{0}

\numberwithin{equation}{section}

\makeatletter
\newcommand{\section@cntformat}{Appendix \thesection:\ }
\makeatother

\setcounter{table}{0}
\renewcommand{\thetable}{\Alph{section}.\arabic{table}}

\titlespacing*{\section}{0pt}{6pt}{4pt}

\section{First-Order and Second-Order Derivatives for the BB1-GMM Markov Model}
\label{sec:supp-derivatives}

Let $\{y_t : t=1,2,\dots,n\}$ be the observed time series data. The joint probability density function of the sequence $\{y_t\}$ under the BB1 copula-based Markov model with a 2-component GMM marginal is:
\begin{equation}
    f(y_1, \dots, y_n \mid \ThetaVec) = \left[ \prod_{t=1}^n f(y_t \mid \psi) \right] \times \left[ \prod_{t=2}^n c(F(y_{t-1}), F(y_t); \theta, \delta) \right].
\end{equation}
Consequently, the log-likelihood function $l(\ThetaVec) = \log f(y_1, \dots, y_n \mid \ThetaVec)$ is defined as:
\begin{align}
    l(\ThetaVec) &= \sum_{t=1}^{n} \log f(y_t) + \sum_{t=2}^{n} \Bigl[ (1+2\theta)\log C_t - (\theta+1)(\log u_{t-1} + \log u_t) \notag \\
    &\quad + (\delta-1)(\log x_{t-1} + \log x_t) + \left(\frac{2}{\delta}-2\right)\log S_t + \log A_t \Bigr],
\end{align}
where $f(y)$ and $F(y)$ are the p.d.f. and c.d.f. of the marginal 2-component normal mixture:
\begin{align*}
    f(y) &= \frac{p}{\sigma_1}\phi\left(\frac{y-\mu_1}{\sigma_1}\right) + \frac{1-p}{\sigma_2}\phi\left(\frac{y-\mu_2}{\sigma_2}\right), \\
    F(y) &= p\Phi\left(\frac{y-\mu_1}{\sigma_1}\right) + (1-p)\Phi\left(\frac{y-\mu_2}{\sigma_2}\right).
\end{align*}
For notational convenience, let $u_t = F(y_t),
\: \:
x_t = u_t^{-\theta}-1,$
and define $
S_t
=
x_{t-1}^{\delta}+x_t^{\delta},
\: \:
s_t
=
1+S_t^{1/\delta},
\: \:
C_t
=
s_t^{-1/\theta}.$
In addition, define
\begin{equation}
A_t
=
(\delta-1)S_t^{-1/\delta}
+\theta\delta+1.
\label{eq:appendix-At}
\end{equation}
Here, \(s_t\) serves as an auxiliary quantity in the representation of
\(C_t\).

Using these quantities, the log-transition density of the BB1 copula is
given by
\begin{align}
\log c_t
={}&
(1+2\theta)\log C_t
-(\theta+1)
\left(
\log u_{t-1}+\log u_t
\right)
\nonumber\\
&+
(\delta-1)
\left(
\log x_{t-1}+\log x_t
\right)
+
\left(
\frac{2}{\delta}-2
\right)
\log S_t
+
\log A_t.
\label{eq:appendix-log-transition}
\end{align}
This supplementary material presents the analytical derivatives used in the
numerical optimization. For \(j=t-1,t\), define
\begin{equation}
\begin{aligned}
u_j &= F(y_j), \:\:
x_j = u_j^{-\theta}-1, \:\:
S_t = x_{t-1}^{\delta}+x_t^{\delta},\\
Z_t &= 1+S_t^{1/\delta}, \:\:
C_t = Z_t^{-1/\theta}, \:\:
A_t = (\delta-1)S_t^{-1/\delta}+\theta\delta+1.
\end{aligned}
\label{eq:supp-notation}
\end{equation}

\subsection{First-order derivatives}

For either copula argument \(q\in\{u,v\}\), the derivative of the
log-copula density takes the common form
\begin{equation}
\frac{\partial\log c}{\partial q}
=
\frac{1+2\theta}{C}C_q
-\frac{\theta+1}{q}
+(\delta-1)\frac{x_q}{x}
+\left(\frac{2}{\delta}-2\right)\frac{S_q}{S}
+\frac{A_q}{A},
\label{eq:app-copula-argument-score}
\end{equation}
where subscripts denote partial differentiation. The required chain-rule
components are
\begin{align*}
x_q &=-\theta q^{-(\theta+1)}, &
S_q &=\delta x^{\delta-1}x_q, \notag\\
Z_q &=\frac{1}{\delta}S^{1/\delta-1}S_q, &
C_q &=-\frac{C}{\theta Z}Z_q, \notag\\
A_q &=-\frac{\delta-1}{\delta}
S^{-(1/\delta+1)}S_q.
\end{align*}

The derivatives with respect to the copula parameters are
\begin{equation}
\begin{aligned}
(x_q)_\theta
&=-q^{-\theta}\log q,
\:\: q\in\{u,v\},
&
S_\theta
&=\delta\sum_{q\in\{u,v\}}
x_q^{\delta-1}(x_q)_\theta,
\\
Z_\theta
&=\frac{1}{\delta}S^{1/\delta-1}S_\theta,
&
C_\theta
&=C\left(
\frac{\log Z}{\theta^2}
-\frac{Z_\theta}{\theta Z}
\right),
\\
A_\theta
&=-\frac{\delta-1}{\delta}
S^{-(1/\delta+1)}S_\theta+\delta.
\end{aligned}
\label{eq:app-theta-chain}
\end{equation}
and
\begin{align}
S_\delta
&=\sum_{q\in\{u,v\}}x_q^\delta\log x_q,
\notag\\
Z_\delta
&=\frac{1}{\delta}S^{1/\delta-1}S_\delta
-\frac{1}{\delta^2}S^{1/\delta}\log S,
\notag\\
C_\delta
&=-\frac{C}{\theta Z}Z_\delta,
\notag\\
A_\delta
&=S^{-1/\delta}
-\frac{\delta-1}{\delta}
S^{-(1/\delta+1)}S_\delta
+\frac{\delta-1}{\delta^2}S^{-1/\delta}\log S
+\theta.
\label{eq:app-delta-chain}
\end{align}

For the two-component Gaussian mixture, write
\begin{equation}
f(y)=\sum_{k=1}^{2}p_k\frac{1}{\sigma_k}\phi(z_k),
\:\:
F(y)=\sum_{k=1}^{2}p_k\Phi(z_k),
\:\:
z_k=\frac{y-\mu_k}{\sigma_k},
\label{eq:app-gmm}
\end{equation}
where \(p_1=p\) and \(p_2=1-p\). For \(k=1,2\),
\begin{align*}
\frac{\partial f(y)}{\partial\mu_k}
&=
p_k\frac{y-\mu_k}{\sigma_k^3}\phi(z_k),
&
\frac{\partial F(y)}{\partial\mu_k}
&=
-\frac{p_k}{\sigma_k}\phi(z_k),
\notag\\
\frac{\partial f(y)}{\partial\sigma_k}
&=
p_k
\left[
-\frac{1}{\sigma_k^2}
+\frac{(y-\mu_k)^2}{\sigma_k^4}
\right]\phi(z_k),
&
\frac{\partial F(y)}{\partial\sigma_k}
&=
-p_k\frac{y-\mu_k}{\sigma_k^2}\phi(z_k).
\end{align*}
The derivatives with respect to \(p\) are
\begin{align*}
\frac{\partial f(y)}{\partial p}
&=
\frac{\phi(z_1)}{\sigma_1}
-\frac{\phi(z_2)}{\sigma_2},
&
\frac{\partial F(y)}{\partial p}
&=
\Phi(z_1)-\Phi(z_2).
\label{eq:app-gmm-p}
\end{align*}

Let $
\boldsymbol{\eta}
=
(\mu_1,\mu_2,\sigma_1,\sigma_2,p)^\top$. 
For any marginal parameter \(\eta_j\), its score has the unified form
\begin{equation*}
\frac{\partial\ell}{\partial\eta_j}
=
\sum_{t=1}^{n}
\frac{f_{\eta_j}(y_t)}{f(y_t)}
+
\sum_{t=2}^{n}
\left[
\frac{\partial\log c_t}{\partial u_{t-1}}
F_{\eta_j}(y_{t-1})
+
\frac{\partial\log c_t}{\partial u_t}
F_{\eta_j}(y_t)
\right].
\label{eq:app-marginal-score}
\end{equation*}

The copula-parameter scores are
\begin{align}
\frac{\partial\ell}{\partial\theta}
={}&
\sum_{t=2}^{n}
\Bigg[
2\log C_t
+\frac{1+2\theta}{C_t}C_{t,\theta}
-\log u_{t-1}-\log u_t
\notag\\
&\quad
+(\delta-1)
\left(
\frac{x_{t-1,\theta}}{x_{t-1}}
+\frac{x_{t,\theta}}{x_t}
\right)
+\left(\frac{2}{\delta}-2\right)
\frac{S_{t,\theta}}{S_t}
+\frac{A_{t,\theta}}{A_t}
\Bigg],
\label{eq:app-theta-score}\\
\frac{\partial\ell}{\partial\delta}
={}&
\sum_{t=2}^{n}
\Bigg[
\frac{1+2\theta}{C_t}C_{t,\delta}
+\log x_{t-1}+\log x_t
-\frac{2}{\delta^2}\log S_t
\notag\\
&\quad
+\left(\frac{2}{\delta}-2\right)
\frac{S_{t,\delta}}{S_t}
+\frac{A_{t,\delta}}{A_t}
\Bigg].
\label{eq:app-delta-score}
\end{align}

\subsection{Second-Order Derivatives}

Numerical maximization of the segment log-likelihood benefits from
stable evaluation of its local curvature. We therefore derive the
Hessian components for the marginal and copula parameters. These
expressions account for both direct parameter effects and chain-rule
contributions because the Gaussian mixture parameters also determine
the copula arguments.

For \(a,b\in\{\mu_1,\mu_2,\sigma_1,\sigma_2,p\}\), the
marginal-density contribution to the Hessian is
\[
\frac{\partial^2\log f(y)}{\partial a\,\partial b}
=
\frac{f_{ab}(y)}{f(y)}
-
\frac{f_a(y)f_b(y)}{f(y)^2}.
\]

Similarly, the second derivative of the copula contribution with
respect to two marginal parameters is
\[
\frac{\partial^2\log c_t}{\partial a\,\partial b}
=
\sum_{r,s\in\{t-1,t\}}
\frac{\partial^2\log c_t}
{\partial u_r\,\partial u_s}
F_a(y_r)F_b(y_s)
+
\sum_{r\in\{t-1,t\}}
\frac{\partial\log c_t}{\partial u_r}
F_{ab}(y_r).
\]

The required argument derivatives are
\begin{align}
\frac{\partial^2\log c}{\partial q^2}
={}&
\frac{1+2\theta}{C}C_{qq}
-
\frac{1+2\theta}{C^2}C_q^2
+
\frac{\theta+1}{q^2}
\notag\\
&+
(\delta-1)\frac{x x_{qq}-x_q^2}{x^2}
+
\left(\frac{2}{\delta}-2\right)
\frac{S S_{qq}-S_q^2}{S^2}
+
\frac{A A_{qq}-A_q^2}{A^2},
\quad q\in\{u,v\}.
\label{eq:app-second-qq}
\end{align}

For \(\kappa\in\{\theta,\delta\}\) and \(q\in\{u,v\}\),
\begin{align}
\frac{\partial^2\log c}
{\partial\kappa\,\partial q}
={}&
\frac{\partial}{\partial\kappa}
\left(\frac{1+2\theta}{C}\right)C_q
+
\frac{1+2\theta}{C}C_{\kappa q}
-
\frac{\mathbb{I}(\kappa=\theta)}{q}
\notag\\
&+
\frac{\partial}{\partial\kappa}
\left[
(\delta-1)\frac{x_q}{x}
\right]
+
\frac{\partial}{\partial\kappa}
\left[
\left(\frac{2}{\delta}-2\right)\frac{S_q}{S}
\right]
+
\frac{A A_{\kappa q}-A_\kappa A_q}{A^2}.
\label{eq:app-second-kappa-q}
\end{align}

All remaining Hessian elements follow directly from
Equations~\eqref{eq:app-second-qq}--\eqref{eq:app-second-kappa-q}
and the required first-order chain-rule quantities.

\paragraph{Parameter--Argument Cross-Derivative Components}

The parameter--argument derivatives required for the copula--marginal
Hessian block are given below. For the derivatives involving \(\theta\),
\begin{align*}
\partial^2_{\theta u}x
&=
u^{-\theta-1}(\theta\log u-1),\\
\partial^2_{\theta u}S
&=
\delta\left[
(\delta-1)x^{\delta-2}
(\partial_\theta x)(\partial_u x)
+x^{\delta-1}\partial^2_{\theta u}x
\right],\\
\partial^2_{\theta u}Z
&=
\frac{1}{\delta}
\left[
\left(\frac{1}{\delta}-1\right)
S^{1/\delta-2}
(\partial_\theta S)(\partial_u S)
+
S^{1/\delta-1}\partial^2_{\theta u}S
\right],\\
\partial^2_{\theta u}C
&=
C\left[
(\partial_\theta\log C)(\partial_u\log C)
+
\partial^2_{\theta u}\log C
\right],\\
\partial^2_{\theta u}\log C
&=
\frac{\partial_u Z}{\theta^2 Z}
+
\frac{(\partial_u Z)(\partial_\theta Z)}{\theta Z^2}
-
\frac{\partial^2_{\theta u}Z}{\theta Z},\\
\partial^2_{\theta u}A
&=
-\frac{\delta-1}{\delta}
\left[
-\left(\frac{1}{\delta}+1\right)
S^{-(1/\delta+2)}
(\partial_\theta S)(\partial_u S)
+
S^{-(1/\delta+1)}
\partial^2_{\theta u}S
\right].
\end{align*}
For the derivatives involving \(\delta\),
\begin{align*}
\partial^2_{\delta u}x
&=0,\\
\partial^2_{\delta u}S
&=
\partial_uS
\left(
\frac{1}{\delta}+\log x
\right),\\
\partial^2_{\delta u}Z
&=
-\frac{1}{\delta^2}S^{1/\delta-1}\partial_uS
+\frac{1}{\delta}S^{1/\delta-1}\partial^2_{\delta u}S\\
&\quad
+\frac{1}{\delta}
\left(\frac{1}{\delta}-1\right)
S^{1/\delta-2}
(\partial_\delta S)(\partial_u S)
-\frac{1}{\delta^3}
S^{1/\delta-1}\log S\,\partial_uS,\\
\partial^2_{\delta u}C
&=
-\frac{C}{\theta}
\left[
-\frac{(\partial_\delta Z)(\partial_uZ)}{Z^2}
+
\frac{\partial^2_{\delta u}Z}{Z}
\right]
+
(\partial_uC)(\partial_\delta\log C),\\
\partial^2_{\delta u}A
&=
-S^{-(1/\delta+1)}
\left[
\frac{\partial_uS}{\delta^2}
+
\frac{\delta-1}{\delta^3}
\log S\,\partial_uS
-
\frac{\delta^2-1}{\delta^2}
S^{-1}(\partial_\delta S)(\partial_uS)
+
\frac{\delta-1}{\delta}
\partial^2_{\delta u}S
\right].
\end{align*}

\paragraph{Argument--Argument Derivative Components}

The second-order derivatives with respect to the copula arguments consist of
the pure argument derivatives
\begin{align*}
\partial^2_{uu}x
&=
\theta(\theta+1)u^{-(\theta+2)},\\
\partial^2_{uu}S
&=
\delta\left[
(\delta-1)x^{\delta-2}(\partial_u x)^2
+x^{\delta-1}\partial^2_{uu}x
\right],\\
\partial^2_{uu}Z
&=
\frac{1}{\delta}\left[
\left(\frac{1}{\delta}-1\right)
S^{1/\delta-2}(\partial_u S)^2
+
S^{1/\delta-1}\partial^2_{uu}S
\right],\\
\partial^2_{uu}C
&=
-\frac{1}{\theta}\left[
-\left(\frac{1}{\theta}+1\right)
Z^{-(1/\theta+2)}(\partial_u Z)^2
+
Z^{-(1/\theta+1)}\partial^2_{uu}Z
\right],\\
\partial^2_{uu}A
&=
-\frac{\delta-1}{\delta}\left[
-\left(\frac{1}{\delta}+1\right)
S^{-(1/\delta+2)}(\partial_u S)^2
+
S^{-(1/\delta+1)}\partial^2_{uu}S
\right].
\end{align*}
Because $S(u,v)=x(u)^\delta+x(v)^\delta$,
the mixed derivative satisfies \(\partial^2_{uv}S=0\). The remaining mixed
argument derivatives are
\begin{align*}
\partial^2_{uv}Z
&=
\frac{1}{\delta}
\left(\frac{1}{\delta}-1\right)
S^{1/\delta-2}
(\partial_u S)(\partial_v S),\\
\partial^2_{uv}C
&=
-\frac{1}{\theta}\left[
-\left(\frac{1}{\theta}+1\right)
Z^{-(1/\theta+2)}
(\partial_u Z)(\partial_v Z)
+
Z^{-(1/\theta+1)}
\partial^2_{uv}Z
\right],\\
\partial^2_{uv}A
&=
\frac{\delta-1}{\delta}
\left(\frac{1}{\delta}+1\right)
S^{-(1/\delta+2)}
(\partial_u S)(\partial_v S).
\end{align*}

\paragraph{Second-Order Parameter-Derivative Components}

The following derivatives enter the copula-parameter block of the Hessian.
For the second derivatives with respect to \(\theta\),
\begin{align*}
\partial^2_{\theta\theta}x_j
&=
u_j^{-\theta}(\log u_j)^2,\\
\partial^2_{\theta\theta}S
&=
\delta\sum_{j=t-1}^{t}
\left[
(\delta-1)x_j^{\delta-2}
(\partial_\theta x_j)^2
+
x_j^{\delta-1}
\partial^2_{\theta\theta}x_j
\right],\\
\partial^2_{\theta\theta}Z
&=
\frac{1}{\delta}
\left[
\left(\frac{1}{\delta}-1\right)
S^{1/\delta-2}(\partial_\theta S)^2
+
S^{1/\delta-1}
\partial^2_{\theta\theta}S
\right],\\
\partial^2_{\theta\theta}C
&=
C\left[
(\partial_\theta\log C)^2
+
\partial^2_{\theta\theta}\log C
\right],\\
\partial^2_{\theta\theta}\log C
&=
-\frac{2\log Z}{\theta^3}
+
\frac{2\,\partial_\theta Z}{\theta^2Z}
+
\frac{(\partial_\theta Z)^2}{\theta Z^2}
-
\frac{\partial^2_{\theta\theta}Z}{\theta Z},\\
\partial^2_{\theta\theta}A
&=
-\frac{\delta-1}{\delta}
\left[
-\left(\frac{1}{\delta}+1\right)
S^{-(1/\delta+2)}(\partial_\theta S)^2
+
S^{-(1/\delta+1)}
\partial^2_{\theta\theta}S
\right].
\end{align*}
The derivatives of \(S\) involving \(\delta\) are
\begin{align*}
\partial^2_{\delta\delta}S
&=
\sum_{j=t-1}^{t}
x_j^\delta(\log x_j)^2,\\
\partial^2_{\theta\delta}S
&=
\sum_{j=t-1}^{t}
x_j^{\delta-1}
\left(1+\delta\log x_j\right)
\partial_\theta x_j.
\end{align*}

Together with the first-order chain-rule quantities, these expressions
provide the Hessian components used in the numerical maximization of
the BB1-GMM segment log-likelihood.

\subsubsection*{Copula-Copula Derivatives (3 elements)}
\begin{align}
    \partial^2_{\theta\theta} l &= \sum_{t=2}^n \left[
    \begin{aligned}
        &\frac{4}{C_t}\partial_\theta C_t + \frac{1+2\theta}{C_t}\partial^2_{\theta\theta} C_t - \frac{1+2\theta}{C_t^2}(\partial_\theta C_t)^2 \\
        &+ (\delta-1)\sum_{j=t-1}^t \frac{x_j \partial^2_{\theta\theta} x_j - (\partial_\theta x_j)^2}{x_j^2} + \left(\frac{2}{\delta}-2\right)\frac{S_t \partial^2_{\theta\theta} S_t - (\partial_\theta S_t)^2}{S_t^2} \\
        &+ \frac{A_t \partial^2_{\theta\theta} A_t - (\partial_\theta A_t)^2}{A_t^2}
    \end{aligned} \right] \\[3ex]
    \partial^2_{\delta\delta} l &= \sum_{t=2}^n \left[
    \begin{aligned}
        &\frac{1+2\theta}{C_t}\partial^2_{\delta\delta} C_t - \frac{1+2\theta}{C_t^2}(\partial_\delta C_t)^2 + \frac{4}{\delta^3} \log S_t \\
        &+ \left(\frac{2}{\delta}-2\right)\frac{S_t \partial^2_{\delta\delta} S_t - (\partial_\delta S_t)^2}{S_t^2} - \frac{4}{\delta^2}\frac{\partial_\delta S_t}{S_t} \\
        &+ \frac{A_t \partial^2_{\delta\delta} A_t - (\partial_\delta A_t)^2}{A_t^2}
    \end{aligned} \right] \\[3ex]
    \partial^2_{\theta\delta} l &= \sum_{t=2}^n \left[
    \begin{aligned}
        &\frac{2}{C_t}\partial_\delta C_t + \frac{1+2\theta}{C_t}\partial^2_{\theta\delta} C_t - \frac{1+2\theta}{C_t^2}\partial_\theta C_t \partial_\delta C_t \\
        &+ \sum_{j=t-1}^t \frac{\partial_\theta x_j}{x_j} - \frac{2}{\delta^2}\frac{\partial_\theta S_t}{S_t} + \frac{A_t \partial^2_{\theta\delta} A_t - \partial_\theta A_t \partial_\delta A_t}{A_t^2} \\
        &+ \left(\frac{2}{\delta}-2\right)\frac{S_t \partial^2_{\theta\delta} S_t - \partial_\theta S_t \partial_\delta S_t}{S_t^2}
    \end{aligned} \right]
\end{align}

\subsubsection*{Copula--Marginal Cross Derivatives}

Let $
\boldsymbol{\alpha}=(\theta,\delta)^{\top},
\: \:
\boldsymbol{\eta}=(\mu_1,\mu_2,\sigma_1,\sigma_2,p)^{\top}$. 
For \(\alpha_j\in\{\theta,\delta\}\) and
\(\eta_k\in\{\mu_1,\mu_2,\sigma_1,\sigma_2,p\}\), the corresponding
cross derivative is
\begin{equation}
\frac{\partial^2 l}{\partial\alpha_j\partial\eta_k}
=
\sum_{t=2}^{n}
\left[
\frac{\partial^2\log c_t}
{\partial\alpha_j\partial u_{t-1}}
\frac{\partial F(y_{t-1})}{\partial\eta_k}
+
\frac{\partial^2\log c_t}
{\partial\alpha_j\partial u_t}
\frac{\partial F(y_t)}{\partial\eta_k}
\right].
\label{eq:copula-marginal-cross}
\end{equation}
This expression gives all \(2\times5=10\) copula--marginal cross
derivatives.

\subsubsection*{Marginal-Parameter Block of the Hessian}

Let $\boldsymbol{\eta}
=
(\mu_1,\mu_2,\sigma_1,\sigma_2,p)^{\top}$
denote the vector of marginal parameters. For
\(a,b\in\{1,\ldots,5\}\), define
\[
f_{t,a}
=
\frac{\partial f(y_t)}{\partial\eta_a},
\quad
f_{t,ab}
=
\frac{\partial^2 f(y_t)}
     {\partial\eta_a\partial\eta_b},
\]
and
\[
\boldsymbol{d}_{t,a}
=
\begin{pmatrix}
\partial_{\eta_a}F(y_{t-1})\\
\partial_{\eta_a}F(y_t)
\end{pmatrix},
\quad
\boldsymbol{d}_{t,ab}
=
\begin{pmatrix}
\partial^2_{\eta_a\eta_b}F(y_{t-1})\\
\partial^2_{\eta_a\eta_b}F(y_t)
\end{pmatrix}.
\]
In addition, let
\[
\boldsymbol{g}_t
=
\begin{pmatrix}
\partial_{u_{t-1}}\log c_t\\
\partial_{u_t}\log c_t
\end{pmatrix},
\quad
\boldsymbol{H}_{c,t}
=
\begin{pmatrix}
\partial^2_{u_{t-1}u_{t-1}}\log c_t
&
\partial^2_{u_{t-1}u_t}\log c_t\\
\partial^2_{u_tu_{t-1}}\log c_t
&
\partial^2_{u_tu_t}\log c_t
\end{pmatrix}.
\]
The \((a,b)\)th element of the marginal-parameter Hessian is
\begin{equation}
\frac{\partial^2 l}
     {\partial\eta_a\partial\eta_b}
=
\sum_{t=1}^{n}
\left(
\frac{f_{t,ab}}{f(y_t)}
-
\frac{f_{t,a}f_{t,b}}{f(y_t)^2}
\right)
+
\sum_{t=2}^{n}
\left(
\boldsymbol{g}_t^{\top}\boldsymbol{d}_{t,ab}
+
\boldsymbol{d}_{t,a}^{\top}
\boldsymbol{H}_{c,t}
\boldsymbol{d}_{t,b}
\right).
\label{eq:marginal-hessian-general}
\end{equation}
Equation~\eqref{eq:marginal-hessian-general} gives all 15 unique elements
of the symmetric \(5\times5\) marginal-parameter Hessian block.

Together, these analytical derivatives characterize the score and
Hessian components of the BB1-GMM likelihood, including the
chain-rule effects arising from the dependence of the copula arguments
on the Gaussian mixture parameters. In the IFM implementation, the
copula parameters are estimated conditional on the estimated margins.
\end{appendix}

\bibliographystyle{apalike}
\bibliography{bibliography}

\end{document}